\documentclass[12pt]{article}
\usepackage[T1]{fontenc}
\usepackage[english]{babel}
\usepackage{a4wide}
\usepackage{kpfonts}
\usepackage{appendix}
\usepackage{dsfont}
\usepackage{amsmath,amsthm}
\usepackage{cancel}
\usepackage{empheq}
\usepackage{psfrag}
\usepackage[hang,center]{caption}
\usepackage{verbatim} 

\usepackage{enumitem}
\usepackage{color}
\usepackage[normalem]{ulem}
\usepackage{fancyhdr}
\usepackage{bm}
\usepackage{xcolor}
\usepackage{empheq}
\usepackage{placeins}
\usepackage{subcaption}
\usepackage{booktabs}
\usepackage{float}
\usepackage{cite}
\usepackage{tikz}
\usetikzlibrary{matrix}
\usepackage{geometry}
\usepackage{booktabs}
\usepackage{multirow} 
\usepackage{multicol}
\usepackage{rotating}
\usepackage{mathtools}
\usepackage{authblk}
\usepackage{mathtools}    

\DeclareMathOperator{\diag}{diag}

\def\paragraph#1{{\bf #1\ }}

\def\CC{\mathrm \hbox{C\hspace{-1.em}\raisebox{.47ex}{
         \textrm{\mbox{$\scriptscriptstyle |$}}}\hspace{+0.8 em} }}
\def\CC{\hskip.2em\raisebox{.22em}{\makebox[0pt][c]{$\scriptscriptstyle |$}}
\hskip-0.25em\mathrm{C}}

 \def\OO{\rm \hbox{O\kern-.34em\raise.47ex
         \hbox{$\scriptscriptstyle |$}\kern-.46em\raise.47ex
         \hbox{$\scriptscriptstyle |$}\kern+0.5 em }}
\def\RR{\mbox{\mathrm I\hspace{-0.50ex}R} }

\newcommand{\norm}[1]{\left\lVert#1\right\rVert}

\def\hcboxcm#1#2{\hbox to #1{\hfill #2 \hfill}}

\def\null{\hbox{}}

\def\tn1{\widetilde n_1}
\def\tn2{\widetilde n_2}
\def\tn{\widetilde n }

\let\ds\displaystyle

\def\be{\begin{equation}}
\def\ee{\end{equation}}
\def\bea{\begin{eqnarray}}
\def\eea{\end{eqnarray}}
\def\bean{\begin{eqnarray*}}
\def\eean{\end{eqnarray*}}

\def\RR{{\mathrm{ I~\hspace{-1.15ex}R}}}

\def\qquad{{\quad\quad}}

\def\={\, = \, }

\def\Box{\leavevmode\vbox{\hrule
     \hbox{\vrule\kern4pt\vbox{\kern4pt}%
           \vrule}\hrule}}
\def\blackbox{\leavevmode\vrule height 5pt width 4pt depth 0pt\relax}
\catcode`@=11

\def\eqalign#1{\null\,\vcenter{\openup1\jot \m@th
   \ialign{\strut \hfil$\displaystyle{##}$ & $\displaystyle{{}##}$\hfil
      \crcr#1\crcr}}\,}
\def\eqalignrll#1{\null\,\vcenter{\openup1\jot \m@th
   \ialign{\strut \hfil$\displaystyle{##}$ & $\displaystyle{{}##}$\hfil
    & $\displaystyle{{}##}$\hfil
      \crcr#1\crcr}}\,}
\def\eqalignrcl#1{\null\,\vcenter{\openup1\jot \m@th
   \ialign{\strut \hfil$\displaystyle{##}$ &\hfil $\displaystyle{{}##}$\hfil
    & $\displaystyle{{}##}$\hfil
      \crcr#1\crcr}}\,}
\def\eqalignno#1{\displ@y \tabskip\@centering
  \halign to\displaywidth{\hfil$\@lign\displaystyle{##}$\tabskip\z@skip
    &$\@lign\displaystyle{{}##}$\hfil\tabskip\@centering
    &\llap{$\@lign##$}\tabskip\z@skip\crcr
    #1\crcr}}
\newcounter{appendix}
\newcounter{sectionz}
\def\appendix{\advance\c@appendix by 1
   \def\thesectionz {\Alph{appendix}}
\def\thesection{\Alph{appendix}} 
   \ifnum\c@appendix=1 \setcounter{section}{-1} \fi
   \@startsection {section}{1}{\z@}{-3.5ex plus -1ex minus 
  -.2ex}{2.3ex plus .2ex}{\large\bf}}

\catcode`@=12
\newtheorem{lemme}{Lemma}[section]  

\newtheorem{theorem}[lemme]{Theorem}

\newtheorem{corollary}[lemme]{Corollary}

\newtheorem{definition}[lemme]{Definition}

\newtheorem{proposition}[lemme]{Proposition}

\newtheorem{remark}[lemme]{Remark} 

\newcounter{hypothesiscounter}

\DeclareMathOperator{\cond}{cond}

\def\deblem{\begin{lemme}\it }
\def\finlem{\end{lemme}}
\def\debthm{\begin{theorem}\it }
\def\finthm{\end{theorem}}
\def\debprop{\begin{proposition} \it}
\def\finprop{\end{proposition}}
\def\debcor{\begin{corollary}\it }
\def\fincor{\end{corollary}}
\def\debdef{\begin{definition}\it}
\def\findef{\end{definition}}
\def\debrem{\begin{remark}\em}
\def\finrem{\null\hfill\blackbox\end{remark}}
 \def\CC{\mathbb{C}}

\def\OO{\mathbb{O}}

\def\RR{\mathbb{R}}

\def \eps{\epsilon}

\def\bfv{\mathbf{v}}

\def\bfx{\mathbf{x}}

\newcommand{\converge}[1]{%
\ensuremath{\displaystyle{\smash{\,\mathop{\rightharpoonup}\limits_{\epsilon \to0}^{\star}\,}}}}

\title{WKB approximation of the fourth-order Schr\"odinger equation in the oscillatory regime}

\author[1]{Giulia Elena Aliffi}
\author[2]{Giovanni Nastasi}

\affil[1]{University of Catania, Department of Mathematics and Computer Science, Viale Andrea Doria, 6, 95125 Catania, Italy,\protect\\ e-mail: \texttt{giulia.aliffi@unict.it}.\vspace{0.5em}}
\affil[2]{University of Enna ``Kore'', Department of Engineering and Architecture, Cittadella Universitaria, 94100 Enna, Italy,\protect\\ e-mail: \texttt{giovanni.nastasi@unikore.it}.\vspace{0.5em}}

\date{}
\graphicspath{{images/}}

\begin{document}

\maketitle


\begin{abstract}
The fourth-order Schr\"odinger equation (SE4) has been recently introduced in \textit{G.E. Aliffi, G. Nastasi, V. Romano, Z. Angew. Math. Phys., 76:155 (2025)} to describe carrier transport in semiconductor devices, such as resonant tunneling diodes (RTDs), when high electric fields are applied and as a consequence when the parabolic band approximation is no longer valid. As for the standard Schr\"odinger equation, the solutions of the SE4 are highly oscillating, requiring specific numerical techniques for an efficient resolution. In this paper, we adapt a Wentzel–Kramers–Brillouin (WKB) based numerical method, originally developed for the resolution of the standard Schr\"odinger equation in \textit{A. Arnold, N. Ben Abdallah, C. Negulescu, SIAM Journal on Numerical Analysis, 49(4) (2011)}, to the fourth-order setting. For the initial-value formulation, we prove well-posedness, $\epsilon$-uniform stability and second-order nodal convergence for fixed $\epsilon$, under the stated assumptions. The efficiency of the proposed approach is then assessed through a comparison with a classical finite-difference method, with particular emphasis on accuracy and computational cost.
\end{abstract}

\section*{Keywords}

Fourth-order Schr\"odinger equation, WKB numerical scheme, Resonant Tunnelling Diode (RTD), Quantum-transport simulation

\section{Introduction}

Highly oscillatory problems arise in a wide range of scientific fields, including quantum mechanics, plasma physics, and acoustics. These problems pose significant numerical challenges, as accurately capturing the oscillatory behavior often requires extremely fine spatial meshes and temporal discretizations, leading to high computational costs and substantial memory requirements. In such contexts, multiscale numerical methods offer an effective alternative. In fact, they allow an accurate resolution of the problem, without resolving all oscillations of the unknown function.

In this paper, we are concerned with a specific, highly oscillatory problem that arises in the description of charge transport in semiconductor devices. More precisely, in \cite{AlNaRo} a fourth-order Schr\"odinger equation (SE4) has been introduced. It extends the classical Schr\"odinger equation (SE) by incorporating higher-order effects that become relevant beyond the standard parabolic band approximation. As a consequence, the associated stationary problem takes the form of a singularly perturbed fourth-order differential equation. In addition, a consistent generalization of both the current density expression and the associated boundary conditions has been derived in \cite{AlNaRo}. Extending this framework further leads to a Schr\"odinger equation of arbitrary order, providing a systematic modeling approach for charge transport in semiconductors operating in the ballistic regime \cite{AlNaRo_bis}.

Such problems naturally arise in the mathematical description of charge transport phenomena in semiconductor devices. When the scale of the device is large enough, the electrons can be treated in a sufficiently accurate manner as classical particles, obeying Newton's laws. Charge transport in such semiconductor devices is then usually described by kinetic models, i.e. the Boltzmann-Poisson system \cite{Jacoboni}, or macroscopic models, such as drift-diffusion \cite{Selberherr}, energy-transport \cite{Jungel} and hydrodynamic models \cite{CaMaRo}. Such models have been firstly developed for microscale semiconductor devices, made of Si or GaAs. Recent applications have been proposed for two-dimensional materials, such as graphene \cite{NaRo2020,NaCaRo}.

The continued miniaturization of electronic devices requires however a quantum mechanical treatment of charge transport. Indeed, at nanometric scales, the classical models fail to capture essential phenomena such as quantum tunneling, interference, and coherence. This is particularly evident in devices such as resonant tunneling diodes (RTDs), where transport properties are governed by tunneling through potential barriers and quantum resonance effects. Several rigorous approaches have been developed to describe such quantum transport, based for example on the Wigner equation \cite{Nedjalkov,Muscato}, the nonequilibrium Green function \cite{Lake}, and on the Schr\"odinger equation \cite{BenAbdallah1997,BenAbdallah2000}. In this last case, the electrons are treated fully quantum mechanically, described via waves propagating through the device under the influence of the crystal (periodic) and exterior applied potentials. Completely different approaches consist of including appropriate corrections to the classical models mentioned above, in order to take into account the various quantum effects \cite{BaNaNeRo,MuNaRoVi,CaRoVi}.

The Wentzel–Kramers–Brillouin (WKB) approximation is a technique used to find approximate solutions of highly oscillatory linear differential equations, including the Schr\"odinger equation. The WKB method consists of expressing the wave-function in terms of an exponential function with a rapidly varying phase. This approach highlights the oscillatory nature of quantum states in classically allowed regions and their exponential decay in classically forbidden regions \cite{Landau,Bender}. A WKB-based numerical scheme for the standard Schr\"odinger equation has been presented in \cite{Negulescu2011}, while a generalization to both oscillatory and evanescent regions has been described in \cite{Negulescu2018}. In \cite{Shu}, the WKB approximation has been applied to a local discontinuous Galerkin discretization to simulate a one-dimensional stationary Schr\"odinger-Poisson problem for an RTD.

The aim of this paper is to develop an efficient numerical strategy for the fourth-order Schr\"odinger equation \cite{AlNaRo}. To this end, we adapt the WKB-based numerical method, originally proposed for the standard Schr\"odinger equation in \cite{Negulescu2011}, to the fourth-order model mentioned above. The resulting scheme is designed to handle the strongly oscillatory and multiscale character of the solutions. Its performance is then systematically assessed through a comparison with a classical finite-difference method, focusing on accuracy, computational efficiency and simulation time. All this shall be done, adopting different energy potential profiles.

The outline of the paper is as follows. In Section \ref{SEC1}, the motivation for this work, together with a detailed description of the SE4, is presented; in Section \ref{SEC2}, the WKB-based numerical method is introduced and the well-posedness, stability, and convergence analysis of the WKB approach is developed; in Section \ref{SEC3}, the WKB scheme is compared with a standard finite-difference approach; finally, Section \ref{SECC} concludes the work with some perspectives for future research.

\section{Background and the fourth-order Schr\"odinger equation (SE4)}\label{SEC1}

Among nanoscale semiconductor devices characterized by highly oscillatory quantum phenomena, resonant tunneling diodes (RTDs) represent a prototypical system. These devices exploit quantum tunneling through potential barriers and resonance effects within quantum wells, leading to oscillatory current–voltage characteristics and negative differential resistance. To simulate such quantum scale electron devices, an accurate resolution of the underlying equations is fundamental for engineering purposes, in order to calibrate the dimensions of the device and to predict the current. To describe the charge transport in RTDs, the basic mathematical model usually used is the Schr\"odinger equation in the effective mass approximation \cite{Lent,Mennemann,He,Pinaud}. It describes the time-evolution of an electron with effective (artificial) mass $m^*$ in an exterior potential $V(x)$. 
Separating the time-variable, the corresponding one particle stationary Schr\"odinger equation reads
\begin{equation} \label{SCH_sta}
-\frac{\hbar^2}{2\, m^*}\,\Delta \psi(\bfx)+V(\bfx)\, \psi(\bfx)=E\, \psi(\bfx)\,, \quad \forall \bfx \in \RR^d\,,
\end{equation}
where $\hbar$ is the reduced Planck constant, $m^*$ the effective electron mass and $E$ the electron energy. For the square-integrable wave function $\psi$ normalized by
$\int_{\mathbb R^d}|\psi(\bfx)|^2\,d\bfx=1$, the quantity
$|\psi(\bfx)|^2\,d\bfx$ represents the probability of finding the
electron in a volume element $d\bfx$ around $\bfx$. The introduction of the effective mass approximation is a simplification, allowing to treat the influence of the periodic crystal potential $U_c(x)$ on the electron indirectly, in other words, the effective mass approximation assumes that the response of an electron in a periodic potential $U_c(x)$ is equivalent to that of a free electron with renormalized mass, called {\it effective mass}. In this case, the energy band structure of the semiconductor is usually approximated near an extremum by a parabolic function, in particular one has the following {\it parabolic dispersion relation}
\be \label{ParaB}
\mathcal{E}(\mathbf{k}) = \frac{\hbar^2}{2\, m^*}\, k^2,
\ee
where $\mathbf{k} \in \RR^d$ is the electron wave-vector and $k$ its modulus. The electron wave-vector is related to the crystal momentum $\mathbf{p}$ by $\mathbf{p}=\hbar\mathbf{k}$. Let us set in the following $\epsilon^2= \hbar^2/2m^*$ for simplicity reasons.\\

In confined systems, e.g. quantum wells, quantum dots or RTDs, and under high electric fields, the electrons access energy-states far from the band extremum, such that the parabolic approximation \eqref{ParaB} is no longer sufficiently accurate. In this case, the Schr\"odinger equation \eqref{SCH_sta} does not remain adequate for a precise description of the carrier dynamics and has to be modified to account for non-parabolic band structures, leading to the fourth-order Schr\"odinger equation.\\

\noindent
\textbf{The fourth-order Schr\"odinger equation (SE4)}

\noindent
As mentioned above, in situations where a high electric field is applied, all the effects of the periodic crystal potential $U_c$ are not any more contained in the effective mass approximation leading to \eqref{ParaB} and the eigenfunctions cannot be strictly approximated by plane waves (following Bloch's theorem \cite{Kittel}). In this case the Schr\"odinger equation has to be modified, according to Luttinger-Kohn's approximation \cite{LutKoh}, by employing a
more involved dispersion relation. 

In particular, in \cite{AlNaRo}, the Kane dispersion relation is adopted
\begin{equation} \label{Kane}
\mathcal{E}(\mathbf{k})\bigl(1+\alpha \mathcal{E}(\mathbf{k})\bigr) = \epsilon^2 k^2,
\end{equation}
where $0<\alpha<1$ is the non-parabolicity factor, depending on the semiconductor material.
For small energies, this relation can be expanded to fourth order in the wave vector, yielding
\begin{equation} \label{eps}
\mathcal{E}(\mathbf{k}) = \epsilon^2 k^2 - \alpha \epsilon^4 k^4.
\end{equation}
This expression shows that $\mathcal{E}(\mathbf{k})$ vanishes at $k=0$ and at 
$k=\pm \sqrt{\frac{1}{\alpha\epsilon^2}}$. Authors in \cite{AlNaRo} restrict the wave vector to the interval 
\begin{equation}
\mathcal{B}=\left[ -\sqrt{\frac{1}{\alpha\epsilon^2}},\,\sqrt{\frac{1}{\alpha\epsilon^2}} \right].
\end{equation}
Within this region, the energy remains non-negative and attains its maximum at $k=\pm\sqrt{\frac{1}{2\alpha\epsilon^2}}$, where $\mathcal{E}(\mathbf{k})=1/(4\alpha)$. Further restrictions on the domain of $k$ are discussed in \cite{AlNaRo_bis}, taking into account both the non-monotonicity of \eqref{eps} and the effective support of the Fermi-Dirac distribution, which is used to evaluate the physical quantities relevant for RTD simulations.

In light of these considerations, the truncated dispersion relation \eqref{eps} naturally leads, as shown in \cite{AlNaRo}, to the corresponding fourth-order Schr\"odinger equation (SE4), which in one dimension takes the form
\be \label{SCH}
-\alpha\epsilon^4\Psi^{''''}(x)-\epsilon^2\Psi^{''}(x)+V(x)\Psi(x)=E\Psi(x)\,, \qquad \forall x \in (0,L)\,,
\ee
where $\Psi(x)$ is the stationary wave-function describing the quantum state of an electron of energy $E$, propagating through a semiconductor crystal lattice subject to the potential $V(x)$. Here $\alpha \in (0,1)$ in units of eV$^{-1}$ is a small parameter and $L$ is the device length. It is also shown that the single-electron probability current density
can be expressed as
\begin{equation}\label{current}
J(\bfx) = \operatorname{Im}\left( \frac{2\epsilon^2}{\hbar} \overline{\Psi}(\bfx)\nabla \Psi(\bfx) + \frac{2\alpha\epsilon^4}{\hbar} \left( \overline{\Psi}(\bfx)\nabla\Delta\Psi(\bfx) - \nabla\overline{\Psi}(\bfx) \Delta\Psi(\bfx) \right) \right).
\end{equation}
The second term on the right hand side of equation \eqref{current} is due to the fourth-order generalization of the Schr\"odinger equation (see \cite{AlNaRo}).

\begin{figure}
\centering
\includegraphics[width=0.9\textwidth]{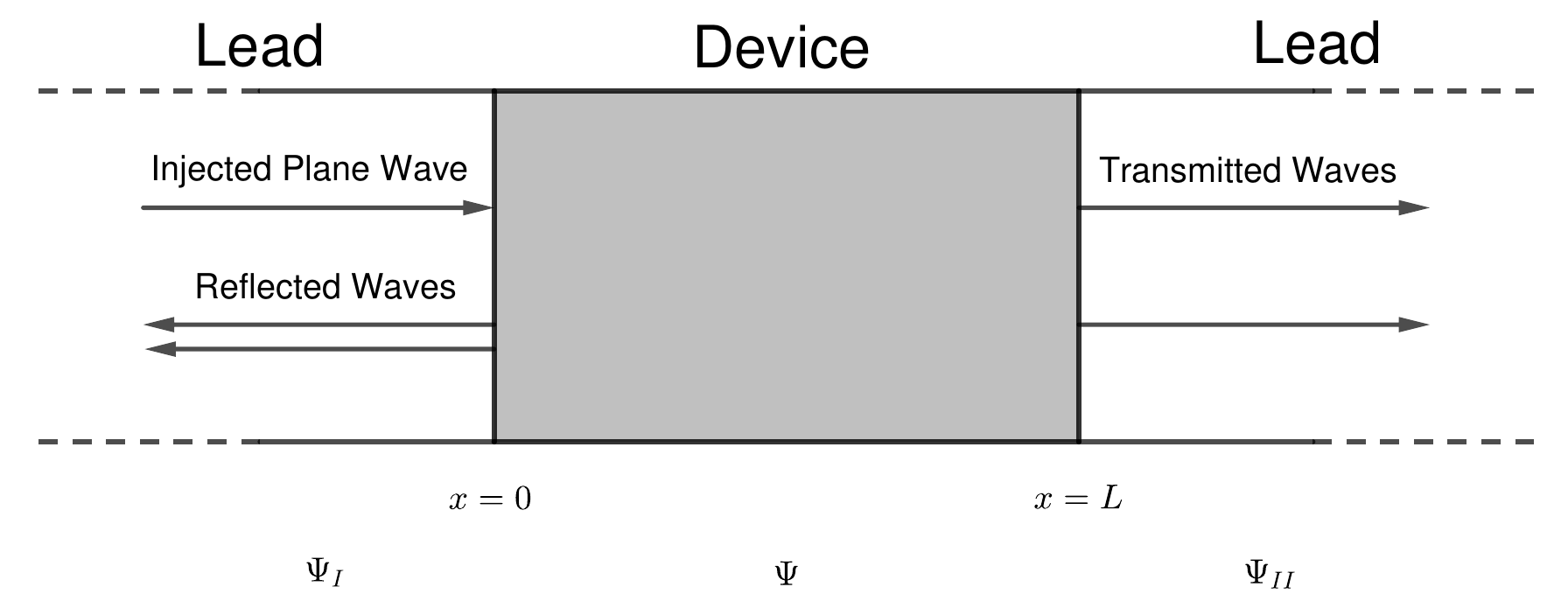}
\caption{Schematic representation of an electron device with two leads. The plane-\-wave $e^{ik_1x}$ is injected from the left. The two reflected waves in the region $x<0$ are $e^{-ik_1x}$ and $e^{-ik_2x}$, while the two transmitted waves in the region $x>L$ are $e^{ik_3x}$ and $e^{ik_4x}$.}\label{FIG:device}
\end{figure}

A commonly adopted schematization in several studies \cite{Lent,BenAbdallah1997,BenAbdallah2000} consists of the description of the semiconductor device together with its contacts, which are treated as infinite waveguides known as access regions or leads. 
Within this framework, the one-dimensional spatial domain is identified with the real line and partitioned into three regions: the left contact, represented by the half-line $]-\infty,0[$; the active region, given by the interval $[0,L]$; and the right contact, corresponding to the half-line $[L,+\infty[$ (see Fig. \ref{FIG:device}). The active region encompasses the core of the semiconductor device, where all significant physical processes occur. The contacts are metallic and are assumed to maintain a constant electrostatic potential throughout. The electrons can enter the active region from both contacts. Based on this model, we assume that the quantum state of an electron entering the waveguide is described by a plane wave. At the entering boundary, it triggers a superposition of two reflected plane waves, whereas a superposition of two transmitted ones is generated at the other boundary. The reason for this assumption will be clarified in the following. Moreover, we assume that $V(x)$ is continuous at the two device–lead interfaces.

The problem \eqref{SCH} is a typical linear, singularly perturbed $4^{\textrm th}$ order ODE, whose solutions are, in the constant potential case $V(x)=V$ and provided that the characteristic roots are distinct, of the form
\begin{equation}\label{eq_psi}
\Psi(x) = \sum_{l=1}^4 c_l e^{\lambda_l x}\,, \qquad  \forall x \in \RR\,,
\end{equation}
where $\lambda_l\in\mathbb{C}$ are the solutions of the characteristic equation 
\begin{equation}\label{eq_car}
\alpha \epsilon^4 \lambda^4 + \epsilon^2 \lambda^2 + E-V = 0,
\end{equation}
given by
\begin{equation}\label{eq_lam}
\lambda_l = \pm \sqrt{-\frac{1}{2\alpha\epsilon^2}\pm \frac{1}{2\alpha\epsilon^2}\sqrt{1-4\alpha(E-V)}}, \qquad l=1,\cdots,4\,,
\end{equation}
and the coefficients $c_l\in\mathbb{C}$ are constants to be determined via the imposed boundary conditions. One observes immediately that with smaller and smaller $\eps$-values the solution becomes more and more oscillating, making the numerical simulation challenging. 

In order to establish boundary conditions for the $4^{th}$ order Schr\"odinger equation \eqref{SCH} at $x=0$ and $x=L$, we shall take advantage of the fact, that in the two leads the potential is assumed constant, and hence the general solution can be here expressed as a superposition of plane-waves. To see this in more detail, let $p_1\in\mathbb{R}$ be the crystal momentum of an electron entering the wave-guide at $x = 0$, thus $p_1>0$. The electron can be represented by an incoming plane-wave, with wave-vector $k_1=p_1/\hbar \in \RR$. Given $k_1$, the electron energy is fixed by
\be
E = \epsilon^2 k_1^2 - \alpha \epsilon^4 k_1^4 + V(0).
\ee
The four solutions of \eqref{eq_car}, with constant potential $V \equiv V(0)$, are in this case 
$$
\lambda_1=i k_1\,, \quad \lambda_2=-i k_1\,, \qquad \lambda_{3,4} = \pm\sqrt{-\frac{1}{\alpha\epsilon^2}+k_1^2}\,.
$$
Since $k_1\in\mathcal{B}$ such solutions are purely imaginary and complex-conjugate. Denoting
\begin{equation}\label{EQ:k2}
k_2 = \sqrt{\frac{1}{\alpha\epsilon^2}-k_1^2}\,,
\end{equation}
the general solution can be written as a linear combination of the four plane-waves $e^{\pm i k_1x}$ and $e^{\pm i k_2x}$, where $\pm k_1$ and $\pm k_2$ represent their wave-vectors. In particular, the plane-waves going to the left (reflected waves) are those corresponding to the negative wave-vectors $-k_1$ and $-k_2$. 

Similarly, let us remark that at the end point $x=L$, the characteristic equation \eqref{eq_car} has the four solutions \eqref{eq_lam} written for $V=V(L)$, but in general, these are complex numbers, the magnitude of $E-V(L)$ being central. The solutions to \eqref{eq_car} for $x=L$ can be indeed written as
\begin{equation}
\lambda_l = \pm\frac{i}{\sqrt{2\alpha\epsilon^2}}\sqrt{1\pm\sqrt{1-4\alpha(E-V(L))}}\,, \quad l=1, \cdots,4\,.
\end{equation}
If $E-V(L)<0$ then the quantity $\sqrt{1+\sqrt{1-4\alpha(E-V(L))}}$ is real and the quantity $\sqrt{1-\sqrt{1-4\alpha(E-V(L))}}$ is purely imaginary.\\
If $E-V(L)>0$, after some algebra, we have
\begin{equation}
\lambda_l = \pm \frac{i}{\sqrt{2\alpha\epsilon^2}}\left( \sqrt{\frac{1+\sqrt{4\alpha(E-V(L))}}{2}}\pm\sqrt{\frac{1-\sqrt{4\alpha(E-V(L))}}{2}} \right)\,, \quad l=1, \cdots,4\,.
\end{equation}
In the case $0<E-V(L)<1/(4\alpha)$ we obtain four purely imaginary solutions, if $E-V(L)=1/(4\alpha)$ we obtain two couples of pure imaginary solutions, and for $E-V(L)>1/(4\alpha)$ we have
\begin{equation}
\operatorname{Re}(\lambda) = \pm \frac{1}{2\sqrt{\alpha\epsilon^2}}\sqrt{-1+\sqrt{4\alpha(E-V(L))}}, \qquad \operatorname{Im}(\lambda) = \pm \frac{1}{2\sqrt{\alpha\epsilon^2}}\sqrt{1+\sqrt{4\alpha(E-V(L))}}.
\end{equation}

We remark that for a generic wave-vector $\tilde{k}=a+ib$ with $a,b\in\mathbb{R}$ and $\tilde{k}\neq 0$, the corresponding wave-function
$$
e^{i\tilde{k}x}=e^{i(a+ib)x}=e^{iax}e^{-bx}
$$
does not explode if and only if $b\geq 0$. Moreover, if $a>0$ the wave-function propagates from left to right, if $a<0$ it progresses in the opposite direction. Thus, in all the previous cases, the wave-vectors which lead to integrable outgoing plane-waves take the form
\begin{equation}\label{EQ:k34}
k_{3,4} = \sqrt{\frac{1}{2\alpha\epsilon^2}\pm\frac{1}{2\alpha\epsilon^2}\sqrt{1-4\alpha(E-V(L))}}.
\end{equation}
We observe that also in the region $x>L$ the general solution can be written as a linear combination of the four plane-waves $e^{\pm i k_3x}$ and $e^{\pm i k_4x}$, where $\pm k_3$ and $\pm k_4$ represent their wave-vectors. In particular, the plane-waves going to the right are the ones corresponding to the positive wave-vectors $k_3$ and $k_4$.
All these considerations are crucial for establishing the so-called {\it transparent} or {\it open boundary conditions} for the Schr\"odinger equation  \eqref{SCH}, which is our aim now. Let us see this in more details. 

Let $\Psi_{\,\mathrm{I}}(x)$ and $\Psi_{\,\mathrm{II}}(x)$ denote the wave-functions in the regions $x<0$ and $x>L$ respectively. As observed above, in such regions the solution has the form \eqref{eq_psi}. In particular, as detailed in \cite{AlNaRo}, we assume the following ansatz which is consistent with the physical arguments discussed above
\begin{equation} \label{RT}
\left\lbrace
\begin{alignedat}{2}
\Psi_{\,\mathrm{I}}(x) &= e^{i k_1 x} + r_1 e^{-i k_1 x} + r_2 e^{-i k_2 x}, && \qquad x<0,\\
\Psi_{\,\mathrm{II}}(x) &= t_1 e^{i k_3 x} + t_2 e^{i k_4 x}, && \qquad x>L,
\end{alignedat}
\right.
\end{equation}
with $r_l,t_l\in\mathbb{C}$, $l = 1,2$ and $k_l > 0$, $l = 1,\ldots,4$ given in \eqref{EQ:k2} and \eqref{EQ:k34}. In \eqref{RT}, $\Psi$ is normalized by its incident amplitude, so that the coefficient of the incident plane wave is one. Accordingly, $\Psi$ is dimensionless and $J$ is the probability current density. With the adopted units, $J$ is expressed in $\mathrm{nm\,fs^{-1}}$. We remark that $\Psi_{\,\mathrm{I}}$ is the sum of the incident plane-wave of wave-vector $k_1$ and the superposition of the two reflected plane-waves of wave-vector $-k_1$ and $-k_2$. Similarly, $\Psi_{\,\mathrm{II}}$ is the superposition of the two transmitted plane-waves of wave-vectors $k_3$ and $k_4$. It is easy to verify that the ansatz \eqref{RT} satisfies equation \eqref{SCH}. 

Following \cite{AlNaRo}, to determine appropriate boundary conditions, the continuity of $\Psi(x)$ and of its derivatives, up to the third order, has been imposed at $x=0$ and $x=L$. These kinds of conditions are usually called transparent boundary conditions (TBCs).

In the case $k_1>0$, $k_1\neq k_2$, and $k_3\neq k_4$, the Schr\"odinger equation \eqref{SCH} is then associated with the following boundary conditions
\begin{empheq}[left=\empheqlbrace]{align}
&i \Psi''(0) - \Psi'(0)(k_1 + k_2) -  i \Psi(0) k_1 k_2  + 2 ik_1 (k_1 + k_2) = 0, \label{B1}\\
&i \Psi'''(0)+i \Psi'(0) (k_1^2 + k_2^2 + k_1 k_2)  - \Psi(0) k_1 k_2 (k_2 + k_1) + 2k_1 k_2 (k_1+k_2) = 0, \label{B2}\\
&i\Psi''(L)+\Psi'(L)(k_3 + k_4) - i \Psi(L) k_3 k_4 =0, \label{B3}\\
&\Psi'''(L)+\Psi'(L)(k_3^2 +k_4^2 + k_3 k_4) - i \Psi(L) k_3 k_4 (k_3 + k_4)=0. \label{B4}
\end{empheq}

If $k_1=k_2$, instead of \eqref{B1}, \eqref{B2}, one has
\begin{empheq}[left=\empheqlbrace]{align}
&2ik_1=\Psi'(0)+ik_1\Psi(0),\label{B11}\\
&-2ik_1^3=ik_1\Psi''(0)+\Psi'''(0), \label{B12}
\end{empheq}
while, if $k_3=k_4$, instead of \eqref{B3}, \eqref{B4}, we get
\begin{empheq}[left=\empheqlbrace]{align}
&\Psi'(L)=ik_3\Psi(L), \label{B21}\\
&\Psi'''(L)=ik_3\Psi''(L). \label{B22}
\end{empheq}
With similar arguments, in the case $k_1 <0$, it is possible to obtain analogous boundary conditions.

In \cite{AlNaRo}, the authors provide a well-posedness result for equation \eqref{SCH} associated with boundary conditions \eqref{B1}–\eqref{B4}.

They also proposed a numerical approach to solve this fourth-order Schr\"odinger problem, which consists in solving numerically firstly four initial value problems corresponding to equation \eqref{SCH} with a set of linearly independent "initial" conditions in $x=0$, i.e. $\Psi_i^j(0)=\delta_{ij}$, $i,j=0,1,2,3$. Thereafter, they impose the boundary conditions \eqref{B1}-\eqref{B4} to obtain the desired solution. This approach, also called {\it shooting method}, permits to employ a high order Runge-Kutta method. Another possible way to solve the Schr\"odinger problem consists of discretizing  simply all the derivatives in equation \eqref{SCH} and in the boundary conditions \eqref{B1}-\eqref{B4}, and then to solve the obtained linear system. Both (finite-difference) approaches require a high number of grid points and may be inaccurate in regions, where $E < V(x)$, which correspond to evanescent wave-functions. For all these reasons, this simple finite-difference approach is not adapted for the simulation of macroscopic quantities, such as the current density in a realistic device. 

As observed in the work \cite{AlNaRo_bis}, for $k > 0$, and under the assumption that all wave vectors are real, the quantity $J$ can be directly inferred from the relation
\begin{align}
    J
&=\frac{\hbar}{m^*}\Big[k_3 |t_1|^2 + \mathfrak{Re}\Big(\bar{t_1}t_2  k_4 e^{i( k_4 -k_3)x}+ \bar{t_2}t_1 k_3 e^{i(k_3 -  k_4)x}\Big)+|t_2|^2  k_4\Big]+\nonumber \\
&-\frac{\alpha \hbar^3}{2m^{*2}}\Big[2 k_3^3|t_1|^2+ \mathfrak{Re}\Big((k_3 + k_4) \Big(k_3^2 \bar{t_2}t_1 e^{i( k_3- k_4 )x} 
+ k_4^2 \bar{t_1}t_2 e^{i( k_4 - k_3 )x} \Big) \Big) + 2  k_4^3|t_2|^2\Big], \label{trans_curr}
\end{align}
evaluated at $x = L$, which represents the transmitted probability current. The expressions of $t_1$ and $t_2$ are given by \cite{AlNaRo} 
\begin{align}
t_1=\frac{i k_4\Psi(L)-\Psi'(L)}{ie^{i k_3 L}(k_4-k_3)}  \quad
t_2=\frac{\Psi'(L)-ik_3\Psi(L)}{ie^{i k_4 L}(k_4- k_3)} \label{t2}
\end{align}
Similar considerations apply for $k< 0$.

\section{WKB based numerical method}\label{SEC2}
The main idea to design a multiscale numerical scheme for the resolution of the Schr\"odinger problem \eqref{SCH}, \eqref{B1}-\eqref{B4} is to use the asymptotic behaviour of the solutions for $\eps \ll 1$ in order to filter out the dominant oscillations with wavelength $\sim \eps$ and amplitude $\sim 1$ from the problem, rendering the problem more manageable. In particular, it will still possess oscillating solutions, but their amplitude will be of order $\eps$. The method we shall introduce in section \ref{SEC21} will be based on the {\bf WKB-approximation}, and its construction will be based on the following steps:
\begin{itemize}
\item  {\bf Step 1:} Transform the $4^{\textrm th}$ order boundary value problem (BVP) \eqref{SCH} into a $1^{\textrm st}$ order system of initial value problems (IVPs);
\item  {\bf Step 2:} Filter out the dominant oscillations from the IVP, by using a WKB-transformation;
  \item {\bf Step 3:} Solve the transformed ODE system, with a standard Crank-Nicolson scheme and transform back to get the original solution of \eqref{SCH}.
\end{itemize}
In order to compare this new scheme with standard ones, we shall briefly present in Section \ref{SEC22} a standard finite-difference scheme, used in our numerical test cases for comparison reasons.

\subsection{WKB-scheme for the SE4}\label{SEC21}

Let us specify now all these steps in more detail. Our starting point is the $4^{\textrm th}$ order BVP
\be \label{SCH_bis}
-\alpha\epsilon^4\Psi^{''''}(x)-\epsilon^2\Psi^{''}(x)-a(x)\Psi(x)=0\,, \qquad \forall x \in (0,L)\,,
\ee
associated with the boundary conditions \eqref{B1}-\eqref{B4} and where we denoted for simplicity reasons $a(x)=E-V(x)$.

\begin{remark}
A distinctive feature of the fourth-order Schr\"odinger equation, compared to its classical second-order counterpart, is the richer structure of its characteristic roots. Indeed, in the constant-potential case, the general solution can be expressed as a linear combination of four exponential modes, as stated in \eqref{eq_psi}, where the characteristic exponents $\lambda_l$ are determined by \eqref{eq_car} and explicitly given by \eqref{eq_lam}. In the general case of a spatially varying potential $V(x)$, the nature of these modes can be locally investigated by considering the corresponding characteristic equation with $V$ evaluated at each point $x$. In particular, when $E-V(x)<0$, two characteristic roots are real and two are purely imaginary, leading to the coexistence of exponentially growing/decaying and oscillatory modes. When $0<E-V(x)<1/(4\alpha)$, all four roots are purely imaginary, corresponding to purely oscillatory modes. Finally, when $E-V(x)>1/(4\alpha)$, the roots have both non-zero real and imaginary parts, giving rise to oscillatory modes with an exponentially varying envelope. It is worth emphasizing that, in the fourth-order setting, the condition $E>V(x)$ identifies the oscillatory regime considered in the WKB formulation, whereas the additional threshold $1/(4\alpha)$ further distinguishes between purely oscillatory modes and oscillatory modes with an exponential envelope.
\end{remark}

For simplicity, throughout this paper we shall restrict our attention to the regime
\begin{equation}
0 < E-V(x) < \frac{1}{4\alpha},\quad \forall x\in (0,L)
\label{relazione}
\end{equation}
in which all four characteristic roots are purely imaginary and the corresponding modes are therefore purely oscillatory.

\bigskip
\noindent
{\bf Step 1:} {\it Transformation step}
\medskip

\noindent Introducing the new vector-function
\[
\begin{array}{rl}
U(x):=\left(
\begin{array}{c}
\Psi(x) \\[2mm]
\frac{\epsilon \Psi'(x)}{\sqrt{a(x)}} \\[2mm]
\frac{\epsilon^2 \Psi''(x)}{a(x)} \\[2mm]
\frac{\epsilon^3 \Psi'''(x)}{a^{3/2}(x)}
\end{array}
\right)
&
\begin{array}{l}
\xleftarrow{} \text{$u_1$}\\
\xleftarrow{} \text{$u_2$}\\
\xleftarrow{} \text{$u_3$}\\
\xleftarrow{} \text{$u_4$}
\end{array}
\end{array}
\]
permits to transform the $4^{\textrm th}$ order BVP \eqref{SCH_bis} into the $1^{\textrm st}$ order system
\begin{equation}
  \left\{
  \begin{array}{l}
    U^{'}(x)=\left[ \frac{1}{\epsilon}A_0(x)+A_1(x)\right]\, U(x)\,, \qquad \forall x \in (0,L)\,,\\[3mm]
    U(0)=U_{ini} \in \RR^4\,,
  \end{array}
  \right.
\label{uau}
\end{equation}

\noindent
with the matrices given by
\begin{equation}
\label{A0A1}
A_0=\left(
\begin{array}{cccc}
0 & \sqrt{a} & 0 & 0\\
0 & 0 & \sqrt{a} & 0 \\
0 & 0 & 0 & \sqrt{a}\\
-\frac{1}{\alpha \sqrt{a}} & 0 & -\frac{1}{\alpha \sqrt{a}} & 0
\end{array}
\right),
\qquad
A_1=\left(
\begin{array}{cccc}
0 & 0 & 0 & 0 \\
0 & -\frac{1}{2}\frac{a'}{a} & 0 & 0\\
0 & 0 & -\frac{a'}{a} & 0\\
0 & 0 &0 &   -\frac{3}{2}\frac{a'}{a}
\end{array}
\right)\,.
\end{equation}
Remark that the first term on the right hand side of \eqref{uau} is dominant due to the $1/\eps$ scaling factor, and it is this matrix-term which gives rise to the high oscillations in the solution. The aim of the next step will be therefore to eliminate this dominant part from the system.\\

\bigskip
\noindent
{\bf Step 2:} {\it Filtering step}
\medskip

\noindent To eliminate the dominant, oscillatory part from the IVP \eqref{uau}, we first diagonalize this system by performing the following change of variable
\be \label{YU}
Y(x):= P^{-1}(x)\, U(x)\,,
\ee
where $P(x)$ is the transformation matrix, containing the eigenvectors of the matrix $A_0$ as columns, such that $P^{-1}(x)\, A_0(x)\, P(x)= D(x)$ with $D(x)$ being the diagonal matrix, composed of the eigenvalues of $A_0$. Straightforward computations lead to the eigenvalues (recall \eqref{eq_lam})

\begin{equation}
\label{eigenvalues}
    \lambda_l(x)= \pm \sqrt{\frac{-1\pm \sqrt{1-4a(x)\alpha}}{2\alpha}}
\end{equation}
for $l=1,\cdots,4$ and $0<a(x)<1/4\alpha$. The corresponding eigenvectors are
$$
\bfv_l(x)=
\left( \begin{array}{ccc}
1 \\[2mm]
\frac{\lambda_l(x)}{\sqrt{a(x)}}\\[2mm]
\frac{\lambda_l^2(x)}{a(x)} \\[2mm]
\frac{\lambda_l^3(x)}{a^{3/2}(x)} 
\end{array} \right)\,,\qquad \forall l=1,\ldots,4\,,
$$
such that the transformation matrix has the form
\begin{equation}
\label{pmatrix}
P(x)=\left(
\begin{array}{cccc}
1 & 1 & 1 & 1 \\[2mm]
\frac{\lambda_1}{\sqrt{a}} & \frac{\lambda_2}{\sqrt{a}}  & \frac{\lambda_3}{\sqrt{a}}  & \frac{\lambda_4}{\sqrt{a}} \\[2mm]
\frac{\lambda_1^2}{a} & \frac{\lambda_2^2}{a} & \frac{\lambda_3^2}{a} & \frac{\lambda_4^2}{a}\\[2mm]
\frac{\lambda_1^3}{a^{3/2}} & \frac{\lambda_2^3}{a^{3/2}} &\frac{\lambda_3^3}{a^{3/2}} &  \frac{\lambda_4^3}{a^{3/2}}
\end{array}
\right)\,.
\end{equation}
The equation for the new variable $Y(x)$ reads now
\be \label{EY}
\left\{
\begin{array}{l}
Y'(x)=\left[\frac{1}{\epsilon}\,D(x)+P^{-1}\,A_1\,P+(P^{-1})'(x)\,P(x)\right]\, Y(x)\,, \qquad \forall x \in (0,L)\,,\\[3mm]
Y(0)=P^{-1}(0)\, U_{ini}\,.
\end{array}
\right.
\ee
Denoting the inverse matrix by $L:=P^{-1}$ its entries are given for all $l=1,\cdots,4$ by
\begin{equation}
\begin{array}{ll}
\label{entriesPinv}
  \ds L_{l1}(x)= - \frac{\Pi_{j \neq l} \lambda_j(x)}{\Pi_{j \neq l} (\lambda_l(x)-\lambda_j(x))}\,, & \ds \quad L_{l2}(x)= \frac{\sqrt{a(x)}\, \sum_{j \neq l} \sum_{k \neq l, k<j} \lambda_j(x) \lambda_k(x)}{\Pi_{j \neq l} (\lambda_l(x)-\lambda_j(x))}\,, \\[5mm]
  \ds  L_{l3}(x)= - \frac{ a(x)\, \sum_{j \neq l} \lambda_j(x)}{\Pi_{j \neq l} (\lambda_l(x)-\lambda_j(x))}\,, & \ds \quad L_{l4}(x)=  \frac{a^{3/2}(x)}{\Pi_{j \neq l} (\lambda_l(x)-\lambda_j(x))}\,.
  \end{array}
\end{equation}

Secondly, we eliminate the dominant term $\frac{1}{\eps}\, D(x)$, by introducing the final change of variable
\be \label{ZY}
Z(x)=exp\left( -\frac{1}{\eps}\, \Phi(x) \right)\,Y(x)\,,
\ee
where we denoted for simplicity reasons the phase-term by
\begin{equation}
\label{Phi}
    \Phi(x):= \int_0^x D(y)\, dy\,.
\end{equation}
The transformed ODE system equation for the final variable $Z(x)$ reads now
\be \label{EZ}
\left\{
\begin{array}{l}
Z'(x)=N_\eps(x)\, Z(x)\,, \qquad \forall x \in (0,L)\\[3mm]
Z(0)=P^{-1}(0)\, U_{ini} \in \CC^4\,,
\end{array}
\right.
\ee
where the matrix-term $N_\eps(x)$ is given by
\be \label{NN}
N_\eps(x):=e^{-\frac{1}{\eps}\, \Phi(x)}\, \left[P^{-1}(x)\,A_1(x)\,P(x)+(P^{-1})'(x)\,P(x) \right]\, e^{\frac{1}{\eps}\, \Phi(x)}\,.
\ee

For the sake of simplicity, from now on we denote with $Q_\eps(x):=e^{\frac{1}{\eps}\, \Phi(x)}$.

\begin{remark}
\label{Qepsunit}
Since the eigenvalues of $A_0(x)$ are purely imaginary under the assumption \eqref{relazione}, the diagonal matrices $e^{\pm \Phi(x)/\eps}$ are unitary. Consequently, $\|N_\eps(x)\|_2\leq \|H(x)\|_2$ with $H(x)=P^{-1}(x)\,A_1(x)\,P(x)+(P^{-1})'(x)\,P(x)$. As a result, provided that $H(x)$ is bounded on $[0,L]$, $N_\epsilon$ is uniformly bounded with respect to $\epsilon$. For a fixed piecewise-affine potential and fixed $\alpha$, boundedness here is understood segmentwise.
\end{remark}

\bigskip
\noindent
{\bf Step 3:} {\it Resolution of the transformed ODE system}
\medskip

\noindent On each affine segment, system \eqref{EZ} is smooth and can be solved using the Crank–Nicolson scheme (or other standard FD-methods, such as Runge-Kutta methods). At interfaces, the matching conditions given in Section \ref{SEC:analysis}, Eq. \eqref{jumpZ} are imposed. In particular, if we denote by $x_n:= n\, \Delta x,\quad n=0, \cdots, N_x$ a homogeneous discretization of the space domain $[0,L]$, the solution of \eqref{EZ} is recovered via the marching procedure for $n=0,\ldots,N_x-1$
\begin{equation}
\label{CN}
    \left( {\mathbb I} - \frac{\Delta x}{2}\, N_\eps(x_{n+1}) \right)\, Z^{n+1}=\left( {\mathbb I} + \frac{\Delta x}{2}\, N_\eps(x_{n}) \right)\, Z^{n}\,, \qquad Z^0:=P^{-1}(0)\, U_{ini} \in \CC^4\,.
\end{equation}

To come back to the original solution of \eqref{uau}, one has finally to transform back as follows
\be \label{TRA}
U(x)=P(x)\, Q_\eps(x)\, Z(x)\,, \qquad \forall x \in [0,L]\,.
\ee
Let us remark here that the wave function and the current density are now recovered simply by
$$
\Psi(x)=u_1(x)\,, \qquad J(x)=2\, \frac{\eps\, \sqrt{a}}{\hbar}\, {\mathcal I}m \left\{  {\bar u}_1\, u_2 + \alpha\, a(x)\, \left[ {\bar u}_1\, u_4-{\bar u}_2\, u_3 \right]\right\}\,.
$$

\begin{remark}
\label{systemdeterminant}
Our WKB-based approach is applied to the fundamental solutions of the differential equation, rather than directly to $\Psi$, since the initial data for $\Psi$ are not known a priori.

Let $\varphi_j$, $j=0,\ldots,3$, denote the fundamental solutions satisfying
\[
\varphi_j^{(l)}(0)=\delta_{l j},
\qquad l,j=0,\ldots,3.
\]
The wave function can then be written as
\[
\Psi(x)=\sum_{j=0}^{3}c_j\varphi_j(x),
\qquad
c_j=\Psi^{(j)}(0).
\]

For positive incoming momentum, with $k_1\ne k_2$ and
$k_3\ne k_4$, imposing the boundary conditions yields
\[
A c=b,
\qquad
c=(c_0,c_1,c_2,c_3)^T,
\qquad
b=(S_1,S_2,R_1,R_2)^T.
\]
The first two rows of $A\in\mathbb C^{4\times4}$
are
\begin{align*}
A_{1,:}
&=
\bigl(-ik_1k_2,\,-(k_1+k_2),\,i,\,0\bigr),\\
A_{2,:}
&=
\bigl(-k_1k_2(k_1+k_2),\,
i(k_1^2+k_2^2+k_1k_2),\,0,\,i\bigr),
\end{align*}
while, for $j=0,\ldots,3$,
\begin{align*}
A_{3,j+1}
&=
i\varphi_j''(L)
+(k_3+k_4)\varphi_j'(L)
-ik_3k_4\varphi_j(L),\\
A_{4,j+1}
&=
\varphi_j'''(L)
+(k_3^2+k_4^2+k_3k_4)\varphi_j'(L)
-ik_3k_4(k_3+k_4)\varphi_j(L).
\end{align*}
Here
\[
S_1=-2ik_1(k_1+k_2),
\qquad
S_2=-2k_1k_2(k_1+k_2),
\qquad
R_1=R_2=0.
\]
Provided that $A$ is invertible, the coefficients $c_j$, and hence the boundary-value solution $\Psi$, are uniquely determined.

The cases $k_1=k_2$ and/or $k_3=k_4$, as well as negative incoming momentum, are treated analogously using the corresponding boundary conditions \cite{AlNaRo}.
\end{remark}

\subsection{Standard FD scheme for the SE4}\label{SEC22}
To compare the just introduced multi-scale WKB-scheme with some standard methods, let us now present a discretization of the equation \eqref{SCH} associated with the boundary conditions \eqref{B1}-\eqref{B4} by a second order central finite difference scheme. We define a uniform mesh in the interval $[0,L]$, by setting
$$
x_j:=j\, \Delta x\,, \qquad \Delta x := L/N_{x}\,, \quad j=0,1,\ldots,N_{x}\,,
$$
with $N_{x}+1$ being the number of grid points.  To discretize the boundary conditions we have to consider two ghost points at each bound of the numerical domain, namely $x_{-2}$, $x_{-1}$, $x_{N_{x}+1}$, $x_{N_{x}+2}$. Consequently, the numerical approximation of equation \eqref{SCH} writes for all $j=0,1,\ldots,N_{x}$
\begin{equation}
-\alpha\epsilon^4 \frac{\Psi_{j+2}-4\Psi_{j+1}+6\Psi_{j}-4\Psi_{j-1}+\Psi_{j-2}}{\Delta x^4} -\epsilon^2 \frac{\Psi_{j-1}-2\Psi_{j}+\Psi_{j+1}}{\Delta x^2}+(V_j-E)\Psi_j=0,
\end{equation}
with $V_j = V(x_j)$, or equivalently
\begin{equation}
\begin{aligned}
&-\alpha\epsilon^4\Psi_{j-2} + \left( 4\alpha\epsilon^4-\epsilon^2\Delta x^2 \right)\Psi_{j-1} + \left( -6\alpha\epsilon^4 + 2\epsilon^2\Delta x^2 +(V_j-E)\Delta x^4 \right)\Psi_j\\
& + \left( 4\alpha\epsilon^4-\epsilon^2\Delta x^2 \right)\Psi_{j+1} -\alpha\epsilon^4\Psi_{j+2} = 0,
\end{aligned}
\end{equation}
providing $N_{x}+1$ linear equations with $N_{x}+5$ unknowns.

Let us pass now to the numerical approximation of the boundary conditions in the case $k_1>0$, $k_1\neq k_2$ and $k_3\neq k_4$. At the boundary $x=0$, the discretization of equation \eqref{B1} reads
\begin{equation}
i\frac{\Psi_{-1}-2\Psi_0+\Psi_1}{\Delta x^2}-(k_1+k_2)\frac{\Psi_1-\Psi_{-1}}{2\Delta x} - i k_1 k_2 \Psi_0 = -2ik_1(k_1+k_2),
\end{equation}
leading to
\begin{equation}
\left( i + (k_1+k_2)\frac{\Delta x}{2} \right)\Psi_{-1} -i \left( 2+k_1 k_2 \Delta x^2\right) \Psi_0 + \left( i - (k_1+k_2)\frac{\Delta x}{2} \right)\Psi_{1} = -2ik_1(k_1+k_2)\Delta x^2.
\end{equation}
The numerical approximation of equation \eqref{B2} writes
\begin{equation}
i\frac{-\Psi_{-2}+2\Psi_{-1}-2\Psi_1+\Psi_2}{2\Delta x^3}+i(k_1^2+k_2^2+k_1k_2)\frac{\Psi_1-\Psi_{-1}}{2\Delta x}-k_1k_2(k_1+k_2)\Psi_0=-2k_1k_2(k_1+k_2),
\end{equation}
or equivalently
\begin{equation}
\begin{aligned}
&-i\Psi_{-2} + i\left( 2 - (k_1^2+k_2^2+k_1k_2)\Delta x^2 \right)\Psi_{-1} -2k_1k_2(k_1+k_2)\Delta x^3\Psi_0 \\
&+ i\left( -2 + (k_1^2+k_2^2+k_1k_2)\Delta x^2 \right)\Psi_{1} +i\Psi_{2} = -4k_1k_2(k_1+k_2)\Delta x^3.
\end{aligned}
\end{equation}
Analogously, at the bound $x=L$, the discretization of equation \eqref{B3} takes the expression
\begin{equation}
i\frac{\Psi_{N_x-1}-2\Psi_{N_x}+\Psi_{N_x+1}}{\Delta x^2}
+ (k_3+k_4)\frac{\Psi_{N_x+1}-\Psi_{N_x-1}}{2\Delta x}
- i k_3 k_4 \Psi_{N_x}=0
\end{equation}
leading to
\begin{equation}
\left( i - (k_3+k_4)\frac{\Delta x}{2} \right)\Psi_{N_x-1}
- i\left( 2 + k_3 k_4 \Delta x^2 \right)\Psi_{N_x}
+ \left( i + (k_3+k_4)\frac{\Delta x}{2} \right)\Psi_{N_x+1}
= 0.
\end{equation}

The numerical approximation of equation \eqref{B4} writes
\begin{equation}
\begin{aligned}
\frac{-\Psi_{N_x-2}+2\Psi_{N_x-1}-2\Psi_{N_x+1}+\Psi_{N_x+2}}{2\,\Delta x^3}
&+ (k_3^2+k_4^2+k_3k_4)
\frac{\Psi_{N_x+1}-\Psi_{N_x-1}}{2\,\Delta x} \\
&- i\,k_3 k_4 (k_3+k_4)\,\Psi_{N_x} = 0 ,
\end{aligned}
\end{equation}
or equivalently
\begin{equation}
\begin{aligned}
&-\Psi_{N_{x}-2} + \left( 2 - (k_3^2+k_4^2+k_3k_4)\Delta x^2 \right) \Psi_{N_{x}-1} - 2i k_3 k_4(k_3+k_4)\Delta x^3 \Psi_{N_{x}} \\
&+ \left( -2 + (k_3^2+k_4^2+k_3k_4)\Delta x^2 \right)\Psi_{N_{x}+1} + \Psi_{N_{x}+2} = 0.
\end{aligned}
\end{equation}

Similarly, it is possible to obtain the discretization of eqs. \eqref{B11}-\eqref{B12}, in the case $k_1=k_2$, and the ones of eqs. \eqref{B21}-\eqref{B22}, in the case $k_3=k_4$. In all the situations, we obtain a linear system with a pentadiagonal matrix of $N_{x}+5$ equations in $N_{x}+5$ unknowns, which we solve numerically. Once the solution $\{\Psi_j\}_{j=0}^{N_x}$ is obtained, the approximation of the current follows straightforwardly, namely for all $j=0\,, \cdots\,, N_x$
\begin{equation}\label{curr_FD}
\begin{aligned}
J(x_j)&\approx \frac{2\epsilon^2}{\hbar}\operatorname{Im}\left(\overline{\Psi}_j\frac{\Psi_{j+1}-\Psi_{j-1}}{2\Delta x}\right) \\
&+\frac{2\alpha\epsilon^4}{\hbar}\operatorname{Im}\left(\overline{\Psi}_j\frac{-\Psi_{j-2}+2\Psi_{j-1}-2\Psi_{j+1}+\Psi_{j+2}}{2\Delta x^3}-\frac{\overline{\Psi}_{j+1}-\overline{\Psi}_{j-1}}{2\Delta x}\frac{\Psi_{j+1}-2\Psi_{j}+\Psi_{j-1}}{\Delta x^2}\right).
\end{aligned}
\end{equation} 

\begin{remark}
In place of computing the probability current density using the finite differences discretization \eqref{curr_FD}, we evaluate it directly using the formula \eqref{trans_curr}, which avoids the additional finite-difference approximation of the derivatives appearing in \eqref{curr_FD} and ensures a lower computational cost.
\end{remark}

\subsection{Well-posedness, stability and convergence analysis}
\label{SEC:analysis}

In this section, we establish the well-posedness, stability, and convergence results of the presented WKB method. For the well-posedness and convergence proofs, we follow the arguments in \cite{Teschl2012,Butcher2016}, with the modifications needed to account for the interfaces. For generality, we consider a potential $V(x)$ of the form
\begin{equation}
\label{eq:rampclass}
V(x)=R(x)+\sum_{\nu=1}^{N_{J}}B_\nu\,
\mathbf 1_{\{x>\xi_\nu\}},\qquad 0<x<L,
\end{equation}
where $R(x)$ is a continuous piecewise-affine function with finitely many corners and $B_\nu$ finite real jump heights located in $0<\xi_1<\cdots<\xi_{N_J}<L$, with $N_J$ finite. Here $\mathbf1_{\{x>\xi_\nu\}}$ denotes the indicator function of $\{x>\xi_\nu\}$, and $N_J$ is the number of jumps. In the regime \eqref{relazione}, we assume that 
\begin{equation}
\label{alimit}
    0<a_{-}\leq a(x)=E-V(x)\leq a_+ <\frac{1}{4\alpha}
\end{equation} 
with $a_{-},a_+\in\mathbb{R}$. From the union of the corners of $R$ and all the jump locations $\xi_\nu$, we derive the following partition of $[0,L]$
\begin{equation}\label{eq:partition}
 0=s_0<s_1<\cdots<s_J=L,\qquad I_j=(s_{j-1},s_j),\quad j=1,\ldots,J
\end{equation}
where $J$ is the number of segments and $a$ has the following segment representation
\begin{equation}\label{eq:piecewise}
 a(x)=a_j(x):=c_j+d_j(x-s_{j-1}),\quad x\in I_j,
 \qquad j=1,\ldots,J,
\end{equation}
where $c_j=a(s_{j-1}^+)$ and $d_j$ is the constant slope of $a_j$.

As a result, the spatial interval is partitioned into subintervals on each of which the potential is affine, while discontinuities may occur at the interfaces between adjacent subintervals. This structure plays an important role in the numerical treatment of the problem, since the discretization must account for both the variation of the potential within each subinterval and its discontinuities at the interfaces. The physical motivation underlying this choice of potential will be discussed in Section \ref{SEC3}.

\begin{definition}
Let $G:\bigcup_{j=1}^{J}I_j\to\mathbb C^{4\times4}$ be a matrix-valued function such that, for every $j$, its restriction to $I_j$ admits a continuous extension $G_j:[s_{j-1},s_j]\to\mathbb C^{4\times4}$. We introduce the norm
\begin{equation}
\label{norminf}
 \norm{G}_\infty:=\max_{1\le j\le J}\max_{x\in[s_{j-1},s_j]}\norm{G_j(x)}_2,
\end{equation}
where $\|\cdot\|_2$  denotes the matrix norm induced by the Euclidean vector norm, i.e.
$$
\norm{G_j(x)}_2=\sup_{v\neq 0}\frac{\norm{G_j(x)v}_2}{\norm{v}_2}.
$$
At an interior partition point $s_j$, the one-sided limits are defined by
$$
G(s_j^-):=G_j(s_j),
\qquad
G(s_j^+):=G_{j+1}(s_j).
$$
These limits need not coincide. At the endpoints, we use $G(0^+):=G_1(0)$ and $G(L^-):=G_J(L)$. The same definition applies to vector-valued functions, with $\|\cdot\|_2$ denoting the Euclidean vector norm.
\end{definition}

The following proposition provides uniform bounds, with respect to the parameter $\eps$, on the eigenvector matrix $P$ and its inverse $P^{-1}$, ensuring that the change of variables remains uniformly well-conditioned as $x$ varies over the computational domain. This estimate is essential to control the amplification of the solution or its errors.

\begin{proposition}\label{plimitations}
In the regime \eqref{alimit}, matrix $P$ is invertible and $P,P^{-1}$ are bounded independently of
$\epsilon$. In particular, if we set
\[
 r:=\alpha^{-1/2},\qquad \rho:=(\alpha a_-)^{-1/2},\qquad
 g:=\min\left\{2\sqrt{a_-},
             \frac{\sqrt{1-4\alpha a_+}}{2\sqrt\alpha}\right\}>0,
\]
one possible explicit pair of bounds is given by
\begin{equation}\label{eq:bounds}
 \begin{aligned}
 K_P&:=2\sqrt{1+\rho^2+\rho^4+\rho^6},\\
 K_Q&:=\frac2{g^3}
          \sqrt{r^6+9a_+r^4+9a_+^2r^2+a_+^3}.
 \end{aligned}
\end{equation}
so that
\[
 \norm P_\infty\le K_P,\qquad
 \norm{P^{-1}}_\infty\le K_Q,\qquad
 \cond_2(P(x))\le K_PK_Q,
\]
where the last inequality holds on every segment, including its
one-sided endpoint values. We remark that for an invertible matrix $C$, we write $\cond_2(C)=\norm C_2\norm{C^{-1}}_2$.
\end{proposition}

\begin{proof}
All pointwise estimates below are taken on an arbitrary closed affine segment. From \eqref{eigenvalues} and \eqref{alimit}, it is possible to express the eigenvalues of $A_0$ as $\pm i b_-$ and $\pm i b_+$, where
\[
 b_\pm:=\sqrt{\frac{1\pm\sqrt{1-4\alpha a}}{2\alpha}}.
\]
Thus, $|\lambda_\ell|\le b_+\le r,\ l=1,2,3,4$, $b_-^2\ge a_-$, and
\[
 b_+-b_-=
 \frac{\sqrt{1-4\alpha a}}{\alpha(b_++b_-)}
 \ge\frac{\sqrt{1-4\alpha a_+}}{2\sqrt\alpha}.
\]
Here we used $b_++b_-\le2/\sqrt\alpha$ and $b_-^2=2a/(1+\sqrt{1-4\alpha a})\ge a_-$. Consequently $|\lambda_\ell-\lambda_j|\ge g$ for $\ell\ne j, \ j=1,2,3,4$. The roots are distinct, so the scaled Vandermonde matrix in \eqref{pmatrix} is invertible. According to \eqref{pmatrix}, $P_{m+1,j}=a^{-\frac{m}{2}}\lambda_j^m$ with $m=0,1,2,3$ and $j=1,2,3,4$. As a result, 
$$
|P_{m+1,j}|=a^{-\frac{m}{2}}|\lambda_j|^m\leq a^{-\frac{m}{2}}\alpha^{-\frac{m}{2}}\leq(a_-\alpha)^{-\frac{m}{2}}=\rho^m .
$$
If we take into account the Frobenius norm $||P(x)||_F=\sqrt{\sum_{m=0}^{3}\sum_{j=1}^{4}|P_{m+1,j}(x)|^2}$, we have
$$
||P(x)||_F^2\leq 4 \sum_{m=0}^{3} \rho^{2m} \quad \Rightarrow \quad ||P(x)||_F\leq 2\sqrt{1+\rho^2+\rho^4+\rho^6}:=K_P.
$$
Since $\|P(x)\|_2\le\|P(x)\|_F\le K_P$, taking the segmentwise maximum yields $\|P\|_\infty\le K_P$.

We observe that $|\Pi_{j \neq l}(\lambda_l(x)-\lambda_j(x))|\geq g^3$. In addition, for indices $k,j\in\{1,2,3,4\}$, we have
$$
 \left|\sum_{j\ne\ell}\lambda_j\right|\le3r,\qquad
 \left|\sum_{\substack{k<j\\k,j\ne\ell}}\lambda_j\lambda_k\right|
       \le3r^2,\qquad
 \left|\prod_{j\ne\ell}\lambda_j\right|\le r^3.
$$
With the column-eigenvector convention in \eqref{pmatrix}, the four inverse coefficients in \eqref{entriesPinv} form row $\ell$ of $P^{-1}$. See \cite{Gautschi1962} for the underlying Vandermonde inverse formula. We therefore estimate the Euclidean norm of that row, denoted by $(P^{-1})_{\ell,:}$, as
\[
 \norm{(P^{-1})_{\ell,:}}_2
 \le\frac1{g^3}
           \sqrt{r^6+9a_+r^4+9a_+^2r^2+a_+^3}.
\]

Since the squared Frobenius norm is the sum of the squared
Euclidean norms of the four rows, we have
\[
\|P(x)^{-1}\|_F^2
=
\sum_{\ell=1}^{4}
\|(P(x)^{-1})_{\ell,:}\|_2^2
\le
\frac{4}{g^6}
\left(
r^6+9a_+r^4+9a_+^2r^2+a_+^3
\right).
\]
Consequently,
\[
\|P(x)^{-1}\|_2
\le
\|P(x)^{-1}\|_F
\le
\frac{2}{g^3}
\sqrt{r^6+9a_+r^4+9a_+^2r^2+a_+^3}
=K_Q.
\]
Taking the segmentwise maximum yields $\norm{P^{-1}}_\infty\le K_Q$. Finally, on every segment, we have
$$
\cond_2(P(x))=\norm{P(x)}_2\norm{P(x)^{-1}}_2\le K_PK_Q.
$$
\end{proof}

\begin{remark}
The eigenvalues \eqref{eigenvalues} are calculated by solving the equation $\alpha \lambda_l^4+\lambda_l^2+a=0,\ l=1,2,3,4$. If we derive with respect to x, we get
$$\lambda_l'=-\frac{a'}{2\lambda_l(1+2\alpha \lambda_l^2)}.$$
This identity holds classically on each affine segment, with $a'=d_j$. By \eqref{alimit},
\[
|\lambda_l(x)|\ge\sqrt{a_-} \qquad and \qquad  
|1+2\alpha\lambda_l(x)^2|
=\sqrt{1-4\alpha a(x)}.
\]
Therefore,
\[
\left|2\lambda_l(x)
\bigl(1+2\alpha\lambda_l(x)^2\bigr)\right|
\ge 2\sqrt{a_-}\sqrt{1-4\alpha a_+}>0.
\]
Hence $P,P^{-1},D$ are smooth on each closed segment and all the derivative maxima used below are finite. A jump or change of slope at an endpoint does not invalidate these segment bounds.
\end{remark}
As stated in Remark \ref{systemdeterminant}, the WKB method is applied separately to each basis function $\varphi_j$, $j=0,1,2,3$. Therefore, the original fourth-order Schr\"odinger equation for each basis function, can be written as a first-order system for
\[
W_j=
\bigl(\varphi_j,\varphi_j',\varphi_j'',\varphi_j'''\bigr)^{\mathsf T},
\]
with bounded, piecewise-continuous coefficients. Its solutions are absolutely continuous on $[0,L]$. Consequently, in the absence of singular interface terms, all four components are continuous across every interface:
\[
\varphi_j^{(m)}(s_i^+)
=
\varphi_j^{(m)}(s_i^-),
\qquad m=0,1,2,3.
\]
Accordingly, the endpoint values of the function and its first three derivatives provide the initial data for the subsequent segment. The ordering of the four eigenvalues is kept fixed on all segments.
Since $\Phi$ is defined by the global integral \eqref{Phi},
$Q_\epsilon$ is continuous at every interface, so that
$Q_\epsilon(s_i^-)=Q_\epsilon(s_i^+)=Q_\epsilon(s_i)$. Although the original state and its first three derivatives
are continuous, the transformed variables $U$ and $Z$ may
jump at potential discontinuities because their definitions
involve the discontinuous coefficient $a$.
Their matching conditions are
\begin{align}
 U(s_i^+)&=J_{U,i}U(s_i^-),\qquad
 J_{U,i}=\diag\left(1,\sqrt{\frac{a^-}{a^+}},
       \frac{a^-}{a^+},\left(\frac{a^-}{a^+}\right)^{3/2}\right),
 \label{jumpU}\\
 Z(s_i^+)&=T_iZ(s_i^-),\qquad
 T_i=Q_\eps(s_i)^{-1}(P^+)^{-1}J_{U,i}P^-Q_\eps(s_i) .
 \label{jumpZ}
\end{align}
where $a^{\pm}$ and $\ P^{\pm}$ represent the values of $a$ and $P$ calculated to the right and to the left of the jump. At a corner with continuous $a$, $J_{U,i}=I$, $P^+=P^-$ and $T_i=I$.

As already stated in Remark \ref{Qepsunit}, $\norm{Q_\eps(x)}_2=\norm{Q_\eps^{-1}(x)}_2=1$ for every $x\in[0,L]$. Consequently, 
\begin{equation*}
 ||T_i||_2=||(P^+)^{-1}J_{U,i}P^-||_2
       \leq K_Q||J_{U,i}||_2K_P.
\end{equation*}
We introduce the finite factor 
\begin{equation}
\label{jumpfactor}
 \mathcal J=\prod_{i=1}^{J-1}\max\{1,||T_i||_2\}.
\end{equation}
Since $a^-/a^+\le a_+/a_-$ and $a_+/a_-\ge1$, all diagonal entries of $J_{U,i}$ have modulus at most $(a_+/a_-)^{3/2}$. The induced $2$-norm of a diagonal matrix is the maximum modulus of its diagonal entries. Using also $T_i=I$ at slope corners,
we obtain
\begin{equation}\label{eq:rampfactorbound}
 ||J_{U,i}||_2\le(a_+/a_-)^{3/2},\qquad
 \mathcal J\le
 \left[\max\{1,K_PK_Q(a_+/a_-)^{3/2}\}\right]^{N_{\!J}}.
\end{equation}

\begin{definition}
For $0\le s\le x\le L$, let $\mathcal T_\epsilon(x,s)$ denote the forward propagator of \eqref{EZ}, including the matching conditions \eqref{jumpZ}, so that
\[
Z(x)=\mathcal T_\epsilon(x,s)Z(s)
\]
for every solution. Specifically, we set $Z(s_i):=Z(s_i^+)$ at interior interfaces, while $Z(0):=Z(0^+)$ and $Z(L):=Z(L^-)$. 
\end{definition}

\begin{remark}
The formulas defining $U$ and $P$ are understood segmentwise. At interior interfaces, we set $U(s_i):=U(s_i^+)$ and $P(s_i):=P(s_i^+)$. At the endpoints, we use $U(0):=U(0^+)$, $P(0):=P(0^+)$, $U(L):=U(L^-)$, and $P(L):=P(L^-)$. 
\end{remark}

We now establish the well-posedness of the transformed problem \eqref{EZ} across the finitely many interfaces, including those corresponding to finite jumps of the potential. In particular, we prove that the solution is uniquely determined by its initial data and that the associated evolution operator satisfies a forward stability estimate, with a bound independent of the parameter $\epsilon$. These results are summarized in the following theorem.

\begin{theorem}
\label{thm:continuous}
For the potential defined in \eqref{eq:rampclass}, assume that condition \eqref{alimit} holds on all its one-sided endpoint limits on each segment. Then, for every initial datum $U_0\in\mathbb{C}^4$, the segment equations \eqref{EZ} together with the matching conditions \eqref{jumpZ} admit a unique solution that is smooth on each closed segment. Here $U_0$ denotes the initial datum $U_{\mathrm{ini}}$ in \eqref{uau}, and the corresponding initial condition for $Z$ is given by $Z(0^+)=P(0^+)^{-1}U_0$. Let $M:=\norm{H}_\infty$. For $0\le s\le x\le L$, the forward propagator satisfies
\begin{align}
 &||\mathcal T_\eps(x,s)||_2\le\mathcal J e^{M(x-s)},
 \label{eq:contstab}\\
 &\mathcal F_\eps(x,s)=P(x)Q_\eps(x)\mathcal T_\eps(x,s)Q_\eps(s)^{-1}P(s)^{-1},\nonumber\\
 &||\mathcal F_\eps(x,s)||_2\le K_PK_Q\mathcal J e^{M(x-s)}.
 \label{eq:Fbound}
\end{align}
At an interface we use the left or right limit, as appropriate to the
propagation. The constants are independent of $\eps$ for the fixed
potential and gaps above.
\end{theorem}

\begin{proof}
The matrices $H$ and $N_\eps$ are continuous on each closed segment. The classical linear IVP therefore has a unique solution there \cite{Teschl2012}. The invertible matrix $T_i,\ i=1,\ldots,J-1$ determines the starting value on the next segment. Repeating this step a finite number of times proves global existence and uniqueness with the stated matching. Also, we observe that matrix $H$ can be expressed as $H(x)=P^{-1}(x)A_1(x)P(x)-P^{-1}(x)P^{'}(x)$. Since $Q_\epsilon(x)$ is unitary, we have
\[
\|N_\epsilon(x)\|_2=\|H(x)\|_2\le M,
\]
where
\[
M=\|H\|_\infty
\le K_Q\bigl(\|A_1\|_\infty K_P+\|P'\|_\infty\bigr)
<\infty.
\]

On each segment, for $s_{j-1}\le s\le x\le s_j,\ \ i=1,\ldots,J-1$ the integral
form of \eqref{EZ} gives
\[
\begin{aligned}
\|Z(x)\|_2
&\le \|Z(s)\|_2
+\int_s^x \|N_\epsilon(t)\|_2\,\|Z(t)\|_2\,dt\\
&\le \|Z(s)\|_2+\int_s^x M\|Z(t)\|_2\,dt.
\end{aligned}
\]

Gronwall's inequality \cite{Teschl2012} therefore yields
\[
\|Z(x)\|_2\le e^{M(x-s)}\|Z(s)\|_2.
\]

Since $Z(x)=\mathcal T_\epsilon(x,s)Z(s)$ for every initial
datum, it follows that
\[
\|\mathcal T_\epsilon(x,s)\|_2\le e^{M(x-s)}.
\]

Combining this local estimate with the matching conditions
\eqref{jumpZ} gives \eqref{eq:contstab}. Indeed, suppose that the interval $[s,x]$ contains $q$ interfaces,
\[
s<s_{i_1}<\cdots<s_{i_q}\leq x.
\]
Let $\mathcal T_\epsilon^{(0)},\ldots, \mathcal T_\epsilon^{(q)}$
denote the propagators on the consecutive subintervals.
At each interface, the solution satisfies the matching condition
\[
Z(s_{i_k}^{+})=  T_{i_k}Z(s_{i_k}^{-}),
\qquad k=1,\ldots,q.
\]
Consequently, the global propagator can be written as
\[
\begin{aligned}
\mathcal T_\epsilon(x,s)
={}&\mathcal T_\epsilon^{(q)}(x,s_{i_q})\,T_{i_q}\,
\mathcal T_\epsilon^{(q-1)}(s_{i_q},s_{i_{q-1}})\cdots
T_{i_2}\,\mathcal T_\epsilon^{(1)}(s_{i_2},s_{i_1})\,
T_{i_1}\,\mathcal T_\epsilon^{(0)}(s_{i_1},s).
\end{aligned}
\]
By the submultiplicativity of the matrix norm and the
single-segment estimate obtained above, we have
\[
\begin{aligned}
\|\mathcal T_\epsilon(x,s)\|_2
&\le
\left(\prod_{k=1}^{q}\|T_{i_k}\|_2\right)
\prod_{l=0}^{q}e^{M\Delta x_l} =
\left(\prod_{k=1}^{q}\|T_{i_k}\|_2\right)
e^{M\sum_{l=0}^{q}\Delta x_l},
\end{aligned}
\]
where $\Delta x_l$ denotes the length of the $l$-th
subinterval. Since $\sum_{l=0}^{q}\Delta x_l=x-s$, we obtain
\begin{equation}
\label{propagatorestreem}
\|\mathcal T_\epsilon(x,s)\|_2
\le
\mathcal Je^{M(x-s)}.
\end{equation}

The identity for $F_\epsilon(x,s)$ in \eqref{eq:Fbound} follows from the change of variables $U=PQ_\epsilon Z$. Its norm bound follows
from \eqref{propagatorestreem}, Proposition~\ref{plimitations}, and $\|Q_\epsilon(x)\|_2=\|Q_\epsilon(s)^{-1}\|_2=1$.
\end{proof}

Let us choose a mesh
\[
0=x_0<\cdots<x_{N_x}=L
\]
containing every partition point $s_j$, $j=0,\ldots,J$, and set
\[
h_n=x_{n+1}-x_n,\qquad n=0,\ldots,N_x-1,
\qquad
h=\max_{0\le n\le N_x-1}h_n.
\]
The mesh has \(N_x+1\) nodes and \(N_x\) cells. Cell \(n\) is \([x_n,x_{n+1}]\), for \(n=0,\ldots,N_x-1\).

Let $z_n^\pm$ denote the numerical approximations of $Z(x_n^\pm)$. According to \eqref{CN}, in each cell we have
\begin{equation}
\label{CN2}
     \left(I-\frac{h_n}{2}N_\eps(x_{n+1}^-)\right)z_{n+1}^-
 =\left(I+\frac{h_n}{2}N_\eps(x_n^+)\right)z_n^+.
\end{equation}
We define the cell propagation matrix $R_n$ as
\begin{equation}
   R_n=\left(I-\frac{h_n}{2}N_\eps(x_{n+1}^-)\right)^{-1}\left(I+\frac{h_n}{2}N_\eps(x_n^+)\right).
\end{equation}

At an ordinary node, we set $z_n^-=z_n^+$. At an interface $x_n=s_i$, the quantities $z_n^-$ and $z_n^+$ denote the numerical values immediately before and after applying the interface map, respectively. They approximate $Z(s_i^-)$ and $Z(s_i^+)$ and satisfy $z_n^+=T_i z_n^-$. In all maxima taken over the mesh nodes and the signs $\pm$, both one-sided values are considered at interior nodes, whereas only $z_0^+$ at $x=0$ and $z_{N_x}^-$ at $x=L$ are included. We now establish two results concerning the stability and convergence of the Crank–Nicolson scheme \eqref{CN2}. The first shows that numerical errors are not amplified in an uncontrolled manner and provides an explicit bound on their propagation. The second establishes second-order convergence with respect to the spatial step $h$ for the transformed system \eqref{EZ}, provided that the matrices, phases, and interface maps are computed exactly and that $\eps$ is kept fixed.

Before presenting these results, we introduce cell residuals $r_n$. For the step from $x_n$ to $x_{n+1}$, $r_{n+1}$ denotes the additive residual in the right-hand side of the cell equation \eqref{CN2}, which accounts for the error introduced during the numerical propagation from one node to the next. All interface maps are applied exactly. More precisely, we denote by $\tilde{z}_n$ the numerical solution in the presence of residuals and by $z_n$ the corresponding solution in their absence, both evaluated at the node $x_n$. The index $i=1,\ldots,J-1$ labels the internal partition points $s_i$ in \eqref{eq:partition}, including potential jumps and slope changes.

\begin{theorem}
\label{thm:discrete}
Given a potential of the form \eqref{eq:rampclass} under
\eqref{alimit}, suppose $hM/2\le\theta<1$. Then, each cell propagation matrix $R_n$ is invertible. For $0\le m<n\le N_x$, let $\mathcal R_{n,m}$ denote the ordered product of cell propagation matrices and interface maps taking $z_m^+$ to $z_n^-$. Thus, interface maps are included only at interfaces strictly between $x_m$ and $x_n$. Then
\begin{equation}\label{eq:prod}
 \norm{\mathcal R_{n,m}}_2\le
       \mathcal J\exp\left(\frac{M(x_n-x_m)}{1-\theta}\right).
\end{equation}
With an initial error $e_0$ and additive right-hand-side cell residuals $r_n$, assuming exact interface matching, the resulting error $e_n^\pm:=\tilde z_n^\pm-z_n^\pm$ satisfies
\begin{equation}\label{eq:resid}
 \max_{n,\,\pm}\norm{e_n^\pm}_2\le
 \mathcal J e^{ML/(1-\theta)}
 \left(\norm{e_0}_2+\frac1{1-\theta}\sum_{k=1}^{N_x}\norm{r_k}_2\right).
\end{equation}
\end{theorem}

\begin{proof}
We observe that on each segment, $\norm{\frac{h_n}{2}N_\eps(x_{n+1}^-)}_2\leq\frac{h_n M}{2}\leq \frac{hM}{2}\leq \theta <1$. The Neumann series guarantees that
\[
I-\frac{h_n}{2}N_\epsilon(x_{n+1}^-)
\]
is invertible. Moreover, using the submultiplicativity of the induced matrix norm \cite{Golub2013}, we obtain
$$\norm{\left(I-\frac{h_n}{2}N_\eps(x_{n+1}^-)\right)^{-1}}_2\leq \frac{1}{1-\norm{\frac{h_n}{2}N_\eps(x_{n+1}^-)}}_2\leq \frac{1}{1-\frac{h_n M}{2}}\leq \frac{1}{1-\theta}.$$

Similarly, since
\[
\left\|\frac{h_n}{2}N_\epsilon(x_n^+)\right\|_2
\le \frac{h_nM}{2}\le\theta<1,
\]
the matrix $I+\frac{h_n}{2}N_\epsilon(x_n^+)$ is invertible. Hence $R_n$ is invertible, being the product of two invertible matrices. 

Setting $q=h_nM/2\in[0,\theta]$, we obtain
\[
\|R_n\|_2
\le \frac{1+q}{1-q}
\le \exp\!\left(\frac{2q}{1-q}\right)
\le \exp\!\left(\frac{h_nM}{1-\theta}\right).
\]

If no interface is crossed between $x_m$ and $x_n$, then
\[
\mathcal R_{n,m}=R_{n-1}R_{n-2}\cdots R_m.
\]
As a result,
\begin{equation*}
    \norm{\mathcal R_{n,m}}_2\leq \norm{R_{n-1}}_2\norm{R_{n-2}}_2\ldots\norm{R_{m}}_2\leq e^{\frac{h_{n-1}M}{(1-\theta)}}e^{\frac{h_{n-2}M}{(1-\theta)}}\ldots e^{\frac{h_{m}M}{(1-\theta)}}=e^{\frac{M(x_n-x_m)}{(1-\theta)}}.
\end{equation*}

When an interface $x_\ell=s_i$ is crossed, the corresponding matrix $T_i$ is inserted in the ordered product between $R_\ell$ and $R_{\ell-1}$, giving the factor $R_\ell T_i R_{\ell-1}$. By submultiplicativity and \eqref{jumpfactor}, the interface contributions are bounded by $\mathcal J$, which gives \eqref{eq:prod}.

We first consider propagation without intervening interfaces, following the standard error-propagation argument for one-step methods \cite{Butcher2016}. The perturbed and unperturbed solutions satisfy
\begin{align*}
    \tilde{z}_{n+1}&=R_n\tilde{z}_n +\left(I-\frac{h_n}{2}N_\eps(x_{n+1}^-)\right)^{-1}r_{n+1} \\
    z_{n+1}&=R_n z_n
 \end{align*}
Consequently, $e_{n}=\tilde{z}_{n}-{z}_{n}=R_{n-1}e_{n-1}+\left(I-\frac{h_{n-1}}{2}N_\eps(x_{n}^-)\right)^{-1}r_{n}$.

Taking into account the norms, we get
\begin{align}
\norm{e_1}_2&\leq \norm{R_0}_2\norm{e_0}_2+\frac{1}{1-\theta}\norm{r_1}_2\leq e^{\frac{h_0M}{1-\theta}}\norm{e_0}_2+\frac{1}{1-\theta}\norm{r_1}_2,\nonumber \\
\norm{e_2}_2&\leq \norm{R_1}_2\norm{e_1}_2+\frac{1}{1-\theta}\norm{r_2}_2\leq \norm{R_1}_2\left(e^{\frac{h_0M}{1-\theta}}\norm{e_0}_2+\frac{1}{1-\theta}\norm{r_1}_2\right)+\frac{1}{1-\theta}\norm{r_2}_2\leq \nonumber \\
& \leq e^{\frac{h_1M}{1-\theta}}\left(e^{\frac{h_0M}{1-\theta}}\norm{e_0}_2+\frac{1}{1-\theta}\norm{r_1}_2\right)+\frac{1}{1-\theta}\norm{r_2}_2, \nonumber \\
&\vdots\nonumber \\
\norm{e_n}_2&\leq e^{\frac{M(x_n-x_0)}{1-\theta}}\norm{e_0}_2+\frac{1}{1-\theta}\sum_{k=1}^{n}e^{\frac{M(x_n-x_{k})}{1-\theta}}\norm{r_k}_2\leq e^{\frac{ML}{1-\theta}}\left(\norm{e_0}_2+\frac{1}{1-\theta}\sum_{k=1}^{n}\norm{r_k}_2\right).
\end{align}
At an interface $x_n=s_i$, both solutions satisfy the exact matching conditions
\[
\tilde z_n^+=T_i\tilde z_n^-,
\qquad
z_n^+=T_i z_n^-.
\]
Consequently,
\[
e_n^+=T_i e_n^-,
\qquad
e_n^\pm:=\tilde z_n^\pm-z_n^\pm.
\]
Iterating the cell and interface error relations and using \eqref{jumpfactor}, we obtain, for every admissible $n$ and sign,
$$
\|e_n^\pm\|_2
\le
\mathcal J e^{ML/(1-\theta)}
\left(
\|e_0\|_2+
\frac{1}{1-\theta}\sum_{k=1}^{n}\|r_k\|_2
\right).
$$
Since
$$
\sum_{k=1}^{n}\|r_k\|_2
\le
\sum_{k=1}^{N_x}\|r_k\|_2,
$$
taking the maximum over all admissible nodes and signs yields \eqref{eq:resid}.
\end{proof}

\begin{theorem}
\label{thm:convergence}
Consider the ramp class \eqref{eq:rampclass} under
\eqref{alimit}. Assume that the matrices, phases, and interface maps are evaluated exactly. Moreover, assume the one-sided rule \eqref{CN2} on an interface-aligned mesh. Define, using ordinary segment derivatives,
\begin{equation}\label{eq:brokenD}
 \mathcal D_\eps=\norm{N_\eps''}_\infty+3M\norm{N_\eps'}_\infty+M^3.
\end{equation}
Under $hM/2\le\theta<1$ and exact initialization,
\begin{align}
 \max_{n,\,\pm}\norm{Z(x_n^\pm)-z_n^\pm}_2
 &\le C h^2\mathcal D_\eps\norm{Z(0^+)}_2,\label{eq:CNerror}\\
 \max_{n,\,\pm}\norm{U(x_n^\pm)-P(x_n^\pm)Q_\eps(x_n)z_n^\pm}_2
 &\le C h^2\mathcal D_\eps\norm{U_0}_2.\label{eq:Uerror}
\end{align}
Here $C$ may depend on $K_P,K_Q,\mathcal J,M,L$ and the fixed
parameter $\theta<1$, but not on $h$ or $\eps$. Since $\epsilon>0$ is fixed, $\mathcal D_\epsilon$ is finite, and estimates \eqref{eq:CNerror}--\eqref{eq:Uerror} establish second-order nodal convergence as $h\to0$.
\end{theorem}

\begin{proof}
On each segment, $a_j$ is affine, its derivative $a_j'=d_j$ is constant, and its range is contained in the fixed compact interval $[a_-,a_+]\subset(0,1/(4\alpha))$. Consequently, $P$, $P^{-1}$, $D$, $A_1$, and $H$ are smooth up to the segment endpoints. For each fixed $\epsilon>0$, the identity $(Q_\epsilon^{\pm 1})'=\pm\epsilon^{-1}D Q_\epsilon^{\pm 1}$ implies that $Q_\epsilon$ and $Q_\epsilon^{-1}$ are also smooth on each closed segment. Hence $N_\epsilon=Q_\epsilon^{-1}H Q_\epsilon$ is smooth segmentwise, and all ordinary segment derivative maxima used below are finite.
Set $H_k=\norm{H^{(k)}}_\infty$, $b_k=\norm{D^{(k)}}_\infty$, $H_0=M$. Starting from $Q_\eps^{-1}Q_\eps=I$, if we derive the first equality with respect to $x$, we get 
$$(Q_\eps^{-1})'Q_\eps+Q_\eps^{-1}Q_\eps'=0.$$

As a result, $(Q_\eps^{-1})^{'}=-Q_\eps^{-1}Q_\eps^{'}Q_\eps^{-1}$. Taking into account $Q_\eps^{'}=\frac{1}{\eps}DQ_\eps$, we derive 
$$(Q_\eps^{-1})^{'}=-\frac{1}{\eps}Q_\eps^{-1}D.$$ 
Consequently, 
\begin{align}
\label{express}
N_\eps'&=(Q_\eps^{-1})'HQ_\eps+Q_\eps^{-1}H'Q_\eps+Q_\eps^{-1}HQ_\eps'=\nonumber \\
&=Q_\eps^{-1}\left(-\frac{1}{\eps}DH+H'+\frac{1}{\eps}HD\right)Q_\eps=\nonumber \\
&=Q_\eps^{-1}\left(H'+\frac{[H,D]}{\eps}\right)Q_\eps
\end{align}
with $[H,D]=HD-DH$. 

Starting from $N_\eps'=Q_\eps^{-1}KQ_\eps$ with $K=H'+\frac{[H,D]}{\eps}$. From \eqref{express} we derive 
\begin{equation}
    N_\eps''=Q_\eps^{-1}\left(K'+\frac{[K,D]}{\eps}\right)Q_\eps
\end{equation}

but $K'=H''+\frac{[H',D]+[H,D']}{\eps}$ and 
$$[K,D]=\left(H'+\frac{[H,D]}{\eps} \right)D-D\left(H'+\frac{[H,D]}{\eps}\right)=[H',D]+\frac{1}{\eps}[[H,D],D].$$ Consequently, 
$$N_\eps^{''}=Q_\eps^{-1}\left(H^{''}+
       \frac{2[H',D]+[H,D']}{\eps}+
       \frac{[[H,D],D]}{\eps^2}\right)Q_\eps.$$
It follows that 
\begin{align*}
 &M_1:=\norm{N_\eps'}_\infty\le H_1+\frac{2b_0M}{\eps},\\
 &M_2:=\norm{N_\eps''}_\infty\le H_2+
       \frac{4b_0H_1+2b_1M}{\eps}+\frac{4b_0^2M}{\eps^2},\\
 &\mathcal D_\eps\le \gamma_0+\frac{\gamma_1}{\eps}+\frac{\gamma_2}{\eps^2},
\end{align*}
where $\gamma_0=H_2+3MH_1+M^3$, $\gamma_1=4b_0H_1+2b_1M+6b_0M^2$ and $\gamma_2=4b_0^2M$. On each segment,
\[
 Z'''=(N_\eps''+2N_\eps'N_\eps+N_\eps N_\eps'+N_\eps^3)Z.
\]
Consequently,
\[
\begin{aligned}
\|Z'''\|_\infty
&\le
\left(
\|N_\epsilon''\|_\infty
+3\|N_\epsilon'\|_\infty\|N_\epsilon\|_\infty
+\|N_\epsilon\|_\infty^3
\right)\|Z\|_\infty
\\
&\le
\mathcal D_\epsilon
\left\|
\mathcal T_\epsilon(\cdot,0^+)Z(0^+)
\right\|_\infty
\\
&\le
\mathcal D_\epsilon\,\mathcal J e^{ML}
\|Z(0^+)\|_2.
\end{aligned}
\]
where the last inequality is obtained by applying Theorem~\ref{thm:continuous} and taking the maximum.

On each mesh cell contained in one affine segment, define
\[
d_n:=
Z(x_{n+1}^-)-Z(x_n^+)
-\frac{h_n}{2}
\left(Z'(x_n^+)+Z'(x_{n+1}^-)\right).
\]
For the scalar trapezoidal-rule error formula, see \cite{QuarteroniSaccoSaleri2007}. In the present vector-valued setting, integration by parts gives 
\[
d_n=-\frac12\int_{x_n}^{x_{n+1}}
(t-x_n)(x_{n+1}-t)Z'''(t)\,\mathrm{d}t.
\]
Taking the Euclidean norm therefore gives
\[
\begin{aligned}
\|d_n\|_2
&\le
\frac{h_n^3}{12}
\max_{x\in[x_n,x_{n+1}]}\|Z'''(x)\|_2
\\
&\le
\frac{h_n^3}{12}\,
\mathcal J e^{ML}\mathcal D_\epsilon
\|Z(0^+)\|_2.
\end{aligned}
\]

Applying \eqref{eq:resid} with $r_{n+1}=d_n$ and $e_0=0$,
and setting $e_n^\pm=Z(x_n^\pm)-z_n^\pm$, gives
\[
\max_{n,\pm}\|e_n^\pm\|_2
\le
\frac{\mathcal J e^{ML/(1-\theta)}}{1-\theta}
\sum_{j=0}^{N_x-1}\|d_j\|_2.
\]
Since $h_j^3\le h^2h_j$ and $\sum_{j=0}^{N_x-1} h_j=L$, we have
\[
\sum_{j=0}^{N_x-1}\|d_j\|_2
\le
\frac{\mathcal J e^{ML}L}{12}\,
h^2\mathcal D_\epsilon\|Z(0^+)\|_2.
\]
Thus \eqref{eq:CNerror} holds with the constant 
\[
C_Z:=
\frac{\mathcal J^2L}{12(1-\theta)}
\exp\left(ML+\frac{ML}{1-\theta}\right).
\]

For the reconstruction in the variable $U$, we use
$\|P(x_n^\pm)\|_2\le K_P$ and
$\|Q_\epsilon(x_n)\|_2=1$.
Moreover, since $Z(0^+)=P(0^+)^{-1}U_0$, we have
$\|Z(0^+)\|_2\le K_Q\|U_0\|_2$. Consequently,
\[
\begin{aligned}
&\max_{n,\pm}
\|U(x_n^\pm)-P(x_n^\pm)Q_\epsilon(x_n)z_n^\pm\|_2
\\
&\qquad\le
K_P\max_{n,\pm}\|Z(x_n^\pm)-z_n^\pm\|_2
\\
&\qquad\le
K_PC_Zh^2\mathcal D_\epsilon\|Z(0^+)\|_2
\\
&\qquad\le
K_PK_QC_Zh^2\mathcal D_\epsilon\|U_0\|_2.
\end{aligned}
\]
Since $K_PK_Q\ge1$, both \eqref{eq:CNerror} and \eqref{eq:Uerror} hold with $C:=K_PK_QC_Z$.
\end{proof}

Using the notation of Remark~\ref{systemdeterminant},$\Psi(x)$ can be written as
\[
\Psi(x)=\sum_{j=0}^{3}c_j\varphi_j(x),
\qquad
Ac=b,
\]
with
\[
c=(c_0,c_1,c_2,c_3)^T,
\qquad
b=(S_1,S_2,R_1,R_2)^T,
\]
where $A$ is the coefficient matrix of the linear system
obtained by imposing the boundary conditions. Let $\varphi_{j,h}$ denote the WKB approximations of the fundamental solutions. Replacing the endpoint values of $\varphi_j$ and their derivatives in $A$ with the corresponding numerical approximations gives the matrix $A_h$. Whenever $A_h$ is invertible, the numerical coefficients and the reconstructed wave function are defined by
\[
A_hc_h=b,
\qquad
c_h=(c_{0,h},c_{1,h},c_{2,h},c_{3,h})^T,
\]
and
\[
\Psi_h(x_n)=\sum_{j=0}^{3}c_{j,h}\varphi_{j,h}(x_n).
\]
Let $E_h=A_h-A$. Under the exact-initialization assumption of Theorem \ref{thm:convergence}, the numerical fundamental solutions satisfy the prescribed initial conditions exactly. Consequently, the first two rows of $A_h$ coincide with those of $A$, and we obtain
\begin{equation}
\label{stima0}
    \|E_h\|_2^2\leq \|E_h\|_F^2=\sum_{j=0}^3|(E_h)_{3,j+1}|^2+\sum_{j=0}^3|(E_h)_{4,j+1}|^2.
\end{equation}
with
\begin{align}
    (E_h)_{3,j+1}&=ie_j^{(2)}+(k_3+k_4)e_j^{(1)}-ik_3k_4e_j^{(0)} \label{Eh1} \\
    (E_h)_{4,j+1}&=e_j^{(3)}+(k_3^2+k_4^2+k_3k_4)e_j^{(1)}-ik_3k_4(k_3+k_4)e_j^{(0)}. \label{Eh2} 
\end{align}
Here $\varphi_{j,h}^{(r)}(L)$ denotes the numerical approximation of $\varphi_j^{(r)}(L)$ reconstructed from the numerical state vector $U_{j,h}$, namely
\[
\varphi_{j,h}^{(r)}(L)
:=
\frac{a(L^-)^{r/2}}{\eps^r}
\bigl(U_{j,h}(L^-)\bigr)_{r+1}
\qquad j,r=0,1,2,3.
\]
In particular, $\varphi_{j,h}^{(0)}(L)=\varphi_{j,h}(L)$. The superscript $(r)$ labels the derivative being approximated.
We define
\[
e_j^{(r)}
:=
\varphi_{j,h}^{(r)}(L)-\varphi_j^{(r)}(L),
\qquad j,r=0,1,2,3.
\]
Under the hypotheses of Theorem \ref{thm:convergence}, for fixed $\epsilon$
\begin{equation*}
    \|U_j(L)-U_{j,h}(L)\|_2\leq Ch^2\mathcal D_\eps \|U_j(0^+)\|_2
\end{equation*}
with $U_j(x)=\left(\varphi_j(x),\eps \frac{\varphi_j^{'}(x)}{\sqrt{a(x)}},\eps^2 \frac{\varphi_j^{''}(x)}{a(x)},\eps^3 \frac{\varphi_j^{'''}(x)}{a(x)^{3/2}} \right)^T$. As a result,
\begin{equation}
\label{stima1}
    |e_j^{(r)}|\leq \frac{a_+^{\frac{r}{2}}}{\eps^r}Ch^2\mathcal D_\eps \|U_j(0^+)\|_2, \quad r=0,1,2,3.
\end{equation}
From \eqref{stima0}, \eqref{Eh1}, \eqref{Eh2} and \eqref{stima1}, and  it follows that 
\[
\|A_h-A\|_2=O(h^2).
\]

\begin{proposition}\label{Ahinv}
Under the assumptions of Theorem \ref{thm:convergence}, let $\eps>0$ be fixed and assume that $A$ is invertible. Then $A_h$ is invertible for sufficiently small $h$ and $\|A_h^{-1}\|_2\leq 2\|A^{-1}\|_2$.
\end{proposition}
\begin{proof}
We observe that $A_h=A(I+A^{-1}E_h)$. Since $\|A^{-1}E_h\|_2\leq \|A^{-1}\|_2\|E_h\|_2\leq \|A^{-1}\|_2Ch^2$ with $C$ constant independent of $h$, there exists $h_0>0$ such that for all $h<h_0$, $\|A^{-1}E_h\|_2\leq\frac{1}{2}$. Consequently, $I+A^{-1}E_h$ is invertible and $\|(I+A^{-1}E_h)^{-1}\|_2\leq\frac{1}{1-\|A^{-1}E_h\|_2}$ \cite{Golub2013}. As a result, $A_h$ is invertible. In addition, $A_h^{-1}=(I+A^{-1}E_h)^{-1}A^{-1}$. It follows 
\begin{equation*}
    \|A_h^{-1}\|_2\leq \|(I+A^{-1}E_h)^{-1}\|_2\|A^{-1}\|_2\leq \frac{1}{1-\|A^{-1}E_h\|_2}\|A^{-1}\|_2\leq 2\|A^{-1}\|_2.
\end{equation*}
\end{proof}

We now observe that $\|c_h-c\|=O(h^2)$. Indeed, since $Ac=b$ and $A_hc_h=b$, subtracting the two systems yields
\[
A_h(c_h-c)=(A-A_h)c.
\]
Under the hypothesis of Prop. \ref{Ahinv}, we have
\[
c_h-c=A_h^{-1}(A-A_h)c
\]
from which it follows that
\[
\|c_h-c\|_2
\leq \|A_h^{-1}\|_2\|A-A_h\|_2\|c\|_2.
\]
By the estimates established above, there exist constants $C_1>0$ and $h_0>0$ such that, for every $0<h<h_0$,
\[
\|A_h^{-1}\|_2\leq 2\|A^{-1}\|_2,
\qquad
\|A-A_h\|_2\leq C_1h^2.
\]
Therefore, for every $0<h<h_0$,
\[
\begin{aligned}
\|c_h-c\|_2
&\leq 2C_1\|A^{-1}\|_2\|c\|_2h^2=C_2h^2,
\end{aligned}
\]
where $C_2=2C_1\|A^{-1}\|_2\|c\|_2$ is independent of $h$.
Consequently,
\[
\|c_h-c\|_2=O(h^2).
\]
Thus, the numerical coefficients converge to the exact coefficients with second-order accuracy. We also observe that
\begin{equation}
    \Psi(x_n)-\Psi_h(x_n)=\sum_{j=0}^3(c_j-c_{j,h})\varphi_j(x_n)+\sum_{j=0}^3 c_{j,h}(\varphi_j(x_n)-\varphi_{j,h}(x_n))\label{psiacc}
\end{equation}
For fixed $\eps>0$, define
\[
M_\varphi:=\max_{0\leq j\leq 3}\sup_{x\in[0,L]}|\varphi_j(x)|<\infty,
\qquad
E_\varphi(h):=\max_{j,n}|\varphi_j(x_n)-\varphi_{j,h}(x_n)|.
\]
Theorem \ref{thm:convergence} gives $E_\varphi(h)=O(h^2)$. Moreover, Proposition \ref{Ahinv} implies, for sufficiently small $h$,
\[
\|c_h\|_2
\leq \|A_h^{-1}\|_2\|b\|_2
\leq 2\|A^{-1}\|_2\|b\|_2.
\]
Thus, $\|c_h\|_2$ is bounded independently of $h$. Applying the Cauchy--Schwarz inequality to Eq. \eqref{psiacc} and using the previously established estimate $\|c_h-c\|_2=O(h^2)$, we obtain
\[
\begin{aligned}
\max_n|\Psi(x_n)-\Psi_h(x_n)|
&\leq
2M_\varphi\|c-c_h\|_2
+2E_\varphi(h)\|c_h\|_2=O(h^2).
\end{aligned}
\]
The constants may depend on the fixed parameter $\eps$,
but are independent of $h$.

This nodal estimate also implies $O(h^2)$ convergence in the discrete $L^1$, $L^2$, and $L^\infty$ norms used in the subsequent numerical section, provided that the discrete $L^1$ and $L^2$ norms are evaluated using positive quadrature weights whose sum is bounded independently of $h$.

\section{Comparison between the WKB and a FD-scheme}\label{SEC3}
In order to assess the efficiency of the WKB method proposed in Sec. \ref{SEC21} for the numerical solution of the fourth-order Schr\"odinger problem \eqref{SCH}, \eqref{B1}-\eqref{B4}, we compare its performance with that of the standard finite-difference (FD) scheme described in Sec.  \ref{SEC22}. The comparison focuses on convergence properties, numerical accuracy, and computational efficiency.

Throughout this section, the \(L^p\) norms are approximated using uniform discrete weights on the comparison grid. Specifically, setting \(\Delta x=L/N_x\), we define, for a nodal error vector \(e=(e_n)_{n=0}^{N_x}\),
$$
\|e\|_{L^p}
:=\left(\Delta x\sum_{n=0}^{N_x}|e_n|^p\right)^{1/p},
\qquad p=1,2,
$$
while the \(L^\infty\) norm is defined as
$$
\|e\|_{L^\infty}
:=\max_{0\leq n\leq N_x}|e_n|.
$$

\begin{figure}[ht]
    \centering    
    \begin{tabular}{cc}
        \includegraphics[width=0.45\textwidth]{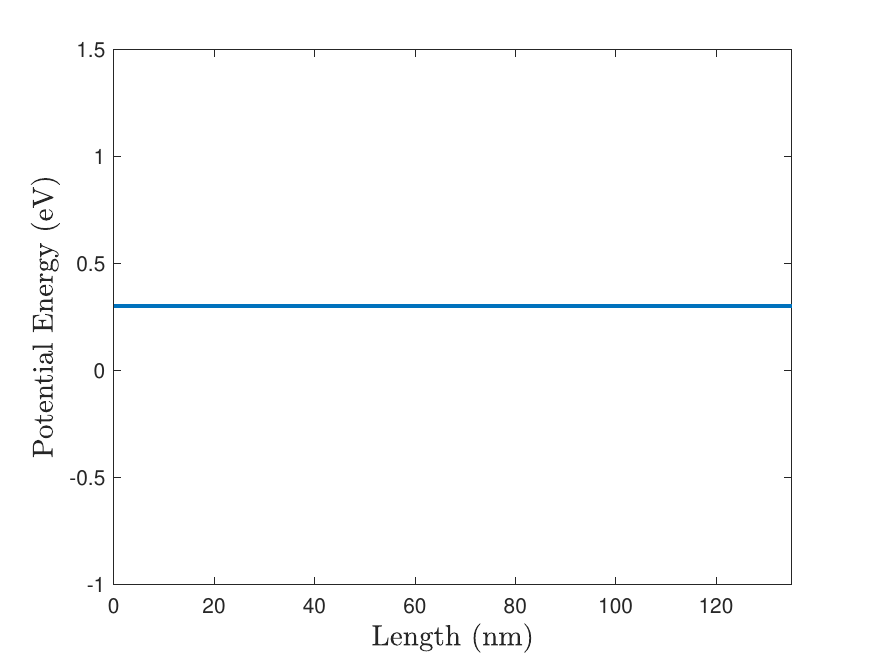} &
        \includegraphics[width=0.45\textwidth]{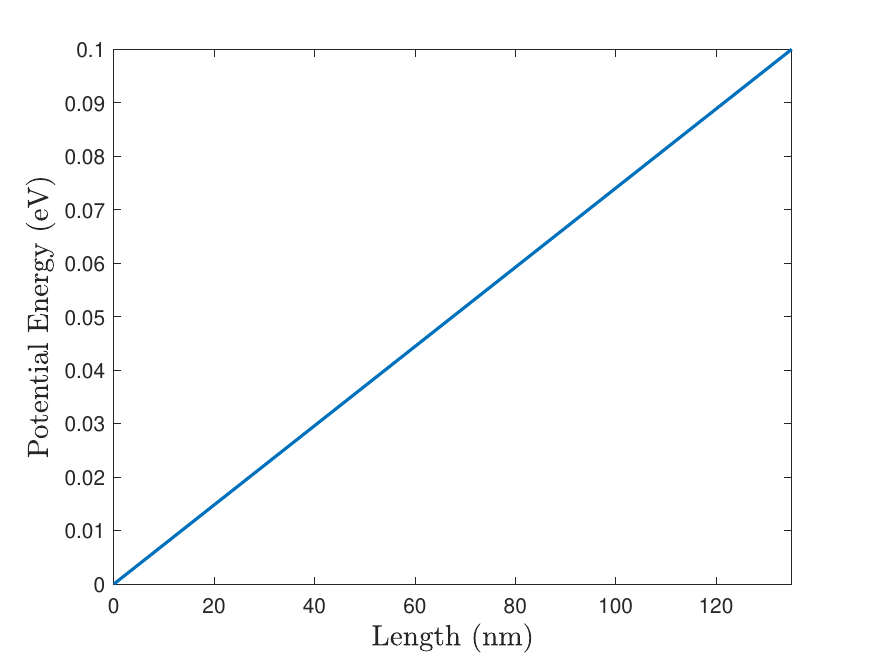} \\
        
        \small Constant Potential Energy & 
        \small Linear Potential Energy\\
    \end{tabular}
    \includegraphics[width=0.45\textwidth]{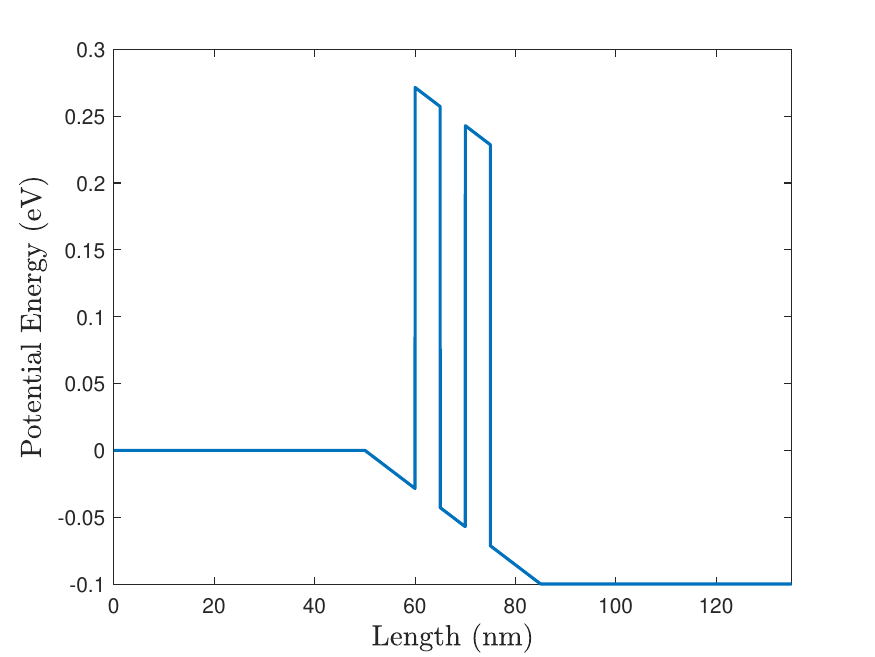} \\
    \small Ramp Potential Energy
    \caption{Plots of the three considered potential energy profiles.}
    \label{3pot}
\end{figure}

For simplicity, we henceforth omit the subscript $x$ in $N_x$. In the following analysis, we consider three representative potential energy profiles as test cases, illustrated in Fig. \ref{3pot}. The first test case corresponds to a constant potential energy, $V(x)=V_C$, $\forall x\in (0,L)$, which allows for an analytical solution in closed form and therefore provides a reference benchmark. The second test case consists of a linear potential energy 
\begin{equation}
V(x)=\frac{V_{lin}}{L}\,x\,, \qquad \forall x \in (0,L)\,,
\label{linpot}
\end{equation}
which was chosen because it represents a physical situation in which a material is subjected to a constant external electric field, and it also provides a good benchmark for testing the numerical method. Finally, the third profile is more physically relevant and involves a ramp-like potential energy given by 
\begin{equation}
V(x) = \left\{
\begin{array}{ll}
    0 & \mbox{if } x \in [0, a_1[ \\[0.2cm]
   (x - a_1)\, \frac{V_L}{a_6 - a_1} &  \mbox{if } x \in [a_1, a_2]\cup [a_3, a_4]\cup [a_5, a_6] \\[0.2cm]
  (x - a_1)\, \frac{V_L}{a_6 - a_1} + V_b & \mbox{if } x \in ]a_2, a_3[ \cup ]a_4, a_5[\\[0.2cm]
V_L & \mbox{if } x \in ]a_6,L]\,,
\end{array}
\right. 
\label{potentialRTD}
\end{equation}
which is the superposition of a double-barrier potential energy and a linear one.

From a qualitative perspective, the potential energy \eqref{potentialRTD}, originally introduced in \cite{He}, captures the essential features of a resonant tunneling diode. Indeed, under an applied bias, the electrostatic potential varies approximately linearly along the transport direction, while the superimposed double-barrier structure models the heterostructure interfaces and the quantum well region where resonant states are formed. The locally flat regions account for electrostatic screening effects caused by charge accumulation, which suppress the local electric field and lead to a negligible voltage drop across these regions. This simplified potential energy profile avoids a fully self-consistent Poisson–Schr\"odinger coupling.

The parameters used in our simulations are listed in Tabs. \ref{paramphys}, \ref{paramlength}. 
These choices ensure that the relation \eqref{alimit} holds for suitable values of $k_1$. The domain length $L = 135$ nm is chosen to match the physical size of the device under investigation. In all simulations, we assume that the wave enters the device from the left. 
\begin{table}[ht]
\centering
\begin{minipage}[t]{0.48\textwidth}
\centering
\begin{tabular}{|c|c|}
\hline
\textbf{Parameter} & \textbf{Value} \\
\hline
$m^*$ & 0.380937 $\mathrm{eV \, fs^2}/\mathrm{nm^2}$ \\
\hline
$\hbar$ & 0.6582 eV fs \\
\hline
$\alpha$ & 0.242 eV$^{-1}$\\
\hline
$V_L$ & $-0.1$ eV \\
\hline
$V_b$ & 0.3 eV \\
\hline
$V_C$ & 0.3 eV \\
\hline
$V_{lin}$ & 0.1 eV \\
\hline
$L$ & 135 nm\\
\hline
\end{tabular}
\caption{Physical parameters adopted for all the potential energy profiles.}
\label{paramphys}
\end{minipage}
\hfill
\begin{minipage}[t]{0.48\textwidth}
\centering
\begin{tabular}{|c|c|}
\hline
\textbf{Transition points} & \textbf{Value} \\
\hline
$a_1$ & 50 nm \\
\hline
$a_2$ & 60 nm \\
\hline
$a_3$ & 65 nm \\
\hline
$a_4$ & 70 nm \\
\hline
$a_5$ & 75 nm \\
\hline
$a_6$ & 85 nm \\
\hline
\end{tabular}
\vspace{0.3cm}  
\caption{Device transition points for the potential energy profile \eqref{potentialRTD}.}
\label{paramlength}
\end{minipage}
\end{table}
Numerical results obtained with both FD and WKB schemes are  presented in the following  for the three cases considered above. This enables us to assess the efficiency of the newly introduced WKB scheme in comparison to a standard finite-difference method.

\subsection{Constant potential energy profile}

In the constant potential case, the analytic solution of the Schr\"odinger equation \eqref{SCH}, \eqref{B1}-\eqref{B4} can be computed explicitly, by expressing the wave-function as
\be \label{rtrt}
\Psi(x)=\sum_{j=0}^3 c_j\varphi_j(x), \qquad \forall x \in \RR\,,
\ee
i.e. a linear combination of fundamental solutions 
\begin{equation}
\varphi_j(x)=d_{j,0}e^{ik_1x}+d_{j,1}e^{ik_2x}+d_{j,2}e^{-ik_1x}+d_{j,3}e^{-ik_2x}, \quad j=0,1,2,3.
\end{equation}
The coefficients $\{d_{j,l}\}_{l,j=0}^3 \in \CC$, are determined by imposing the initial conditions $\varphi_j^{(l)}(0)=\delta_{lj}$ for $l,j=0,1,2,3$, which leads to the linear system to be solved
\[
D{\bf d_j} = {\bf b_j}\,,
\]
where
\[
D =
\begin{bmatrix}
1 & 1 & 1 & 1 \\
ik_1 & ik_2 & -ik_1 & -ik_2 \\
-k_1^2 & -k_2^2 & -k_1^2 & -k_2^2 \\
-ik_1^3 & -ik_2^3 & ik_1^3 & ik_2^3
\end{bmatrix},
\qquad
{\bf d_j} =
\begin{bmatrix}
d_{j,0} \\
d_{j,1} \\
d_{j,2} \\
d_{j,3}
\end{bmatrix},
\qquad
{\bf b_j} =
\begin{bmatrix}
0 \\
\vdots \\
1 \\
\vdots \\
0
\end{bmatrix}
 \leftarrow \textrm{position}\,\,j \]
with the nonzero entry of $\mathbf{b}_j$ located at position $j$. The coefficients $c_j \in \CC$ in the expression \eqref{rtrt} are then determined by enforcing the boundary conditions \eqref{B1}-\eqref{B4}, which leads to the system 
\begin{equation}
\left\{
    \begin{array}{l}
\displaystyle ic_2-c_1(k_1+k_2)-c_0ik_2k_1=S_1\\[3mm]
\displaystyle ic_3+ic_1(k_2^2+k_1^2+k_2k_1)-c_0k_1k_2(k_1+k_2)=S_2\\[3mm]
\displaystyle \sum_{j=0}^3\left[ i\varphi_j^{''}(L)+\varphi_j^{'}(L)(k_3+k_4) -ik_3k_4\varphi_j(L)\right]c_j=0\\[3mm]
\displaystyle \sum_{j=0}^3\left[ \varphi_j^{'''}(L)+\varphi_j^{'}(L)(k_4^2+k_3^2+k_3k_4) - ik_3k_4(k_4+k_3)\varphi_j(L)\right]c_j=0\,,
\end{array}
\right.
\end{equation} 
with $S_1=-2ik_1(k_1+k_2)$ and $S_2=-2k_1k_2(k_1+k_2)$ (see \cite{AlNaRo} for more details).\\

\begin{figure}
    \centering
    \includegraphics[width=0.8\linewidth]{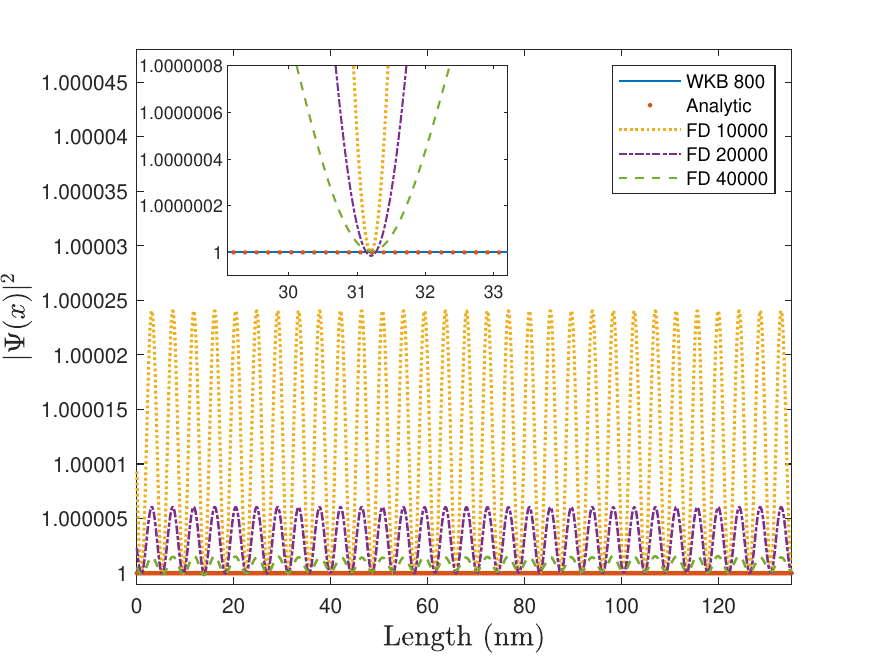}
    \caption{Analytic and numerical wave-function squared modulus $|\Psi(x)|^2$ for the constant potential $V_C$ and $k_1 = 0.7264\,\mathrm{nm}^{-1}$.} 
    \label{Comparison}
\end{figure}

\begin{figure}[ht]
    \centering
    \setlength{\tabcolsep}{-6pt} 
    
    \begin{tabular}{ccc}
        \includegraphics[width=0.49\textwidth]{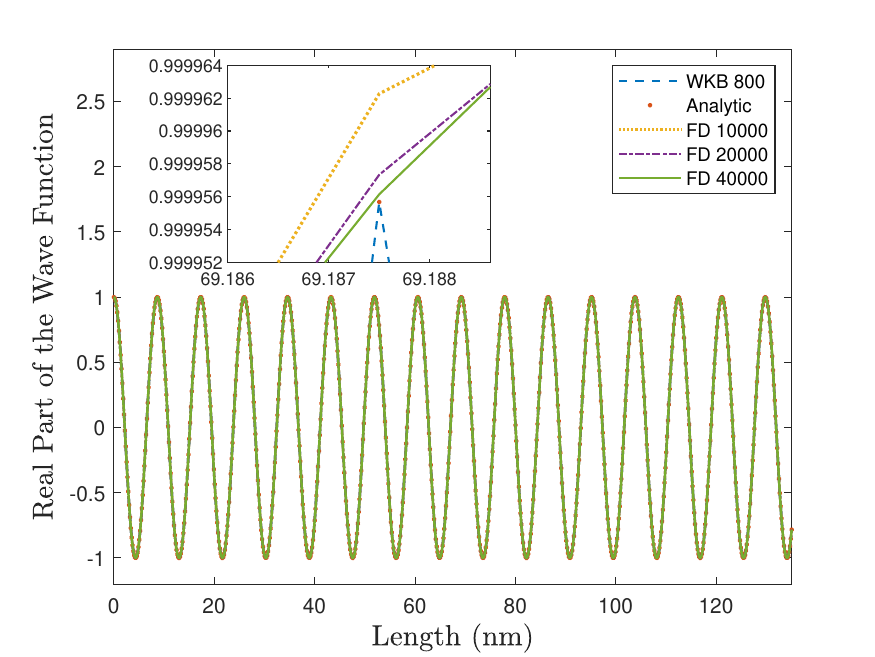} &
        \includegraphics[width=0.49\textwidth]{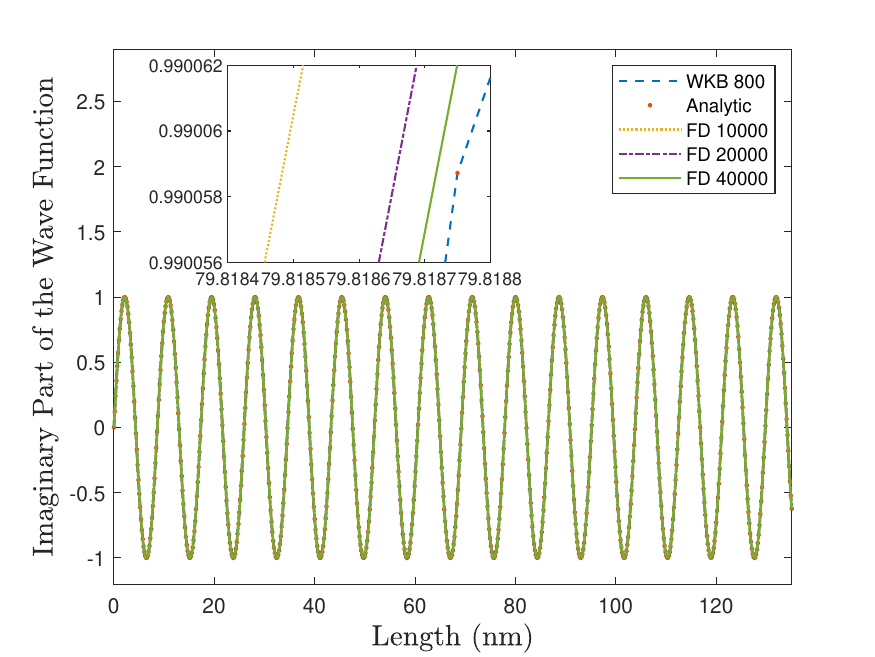} \\
        
    \end{tabular}

    \caption{Analytic and numerical real and imaginary parts of the wave function, ${\mathcal R}e(\Psi)$ and ${\mathcal I}m(\Psi)$, for the constant potential $V_C$ and $k_1 = 0.7264\,\mathrm{nm}^{-1}$.}    \label{ImagReal}
\end{figure}

We remark that in the constant potential test case, the WKB solution is explicitly computable, yielding the exact solution. Figures~\ref{Comparison}–\ref{ImagReal} show the square of the modulus of the wave function $\Psi$, solution of Eqs.~\eqref{SCH} and \eqref{B1}–\eqref{B4}, together with its real and imaginary parts, for $k_1 = 0.7264$ nm$^{-1}$. The results include the analytic solution, the WKB solution coincident with the analytic one, and the finite-difference numerical solutions. The numerical computations are performed on a domain discretized in 800 intervals for the WKB scheme, and 10000, 20000, and 40000 intervals for the finite-difference method.

\begin{figure}
    \centering
    \includegraphics[width=0.7\linewidth]{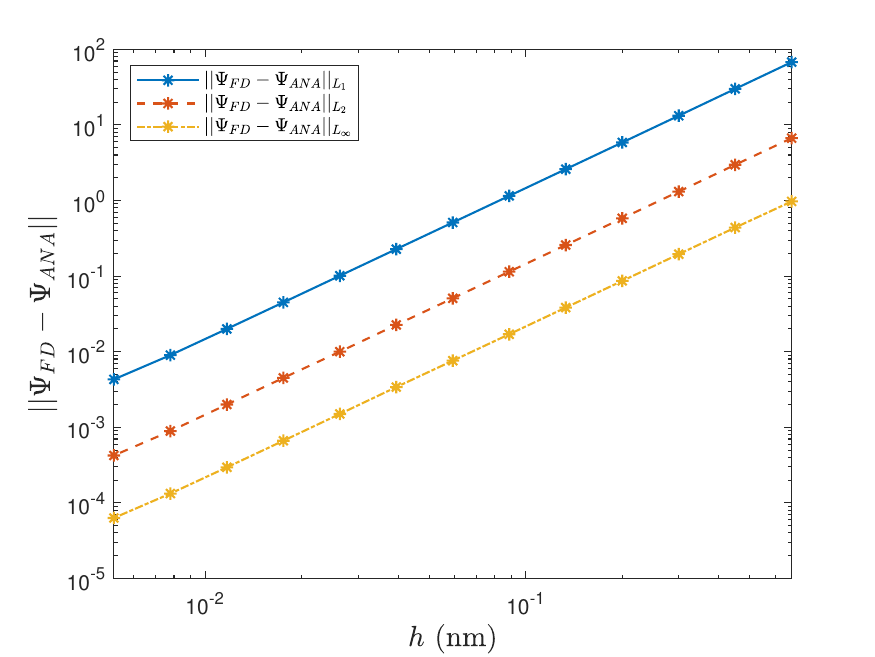}
    \caption{Log-Log plots of $||\Psi_{FD}-\Psi_{ANA}||_{L^p}$, where $p=1,2,\infty$, with respect to the mesh size $h$. The respective slopes are  $s_1=1.995$, $s_2=1.994$ and $s_\infty=1.992$.}
    \label{loglogerroriDF}
\end{figure}

As observed in Fig. \ref{Comparison}-\ref{ImagReal}, the WKB solution perfectly matches the exact analytic result. In contrast, the finite-difference (FD) solution only approaches the analytic solution as the number of intervals increases. This limitation of the FD scheme arises from the oscillatory behavior of the wave function, which requires a large number of intervals (typically at least 5 points per wavelength), making the simulations computationally expensive. Table~\ref{tollconstant} reports the $L^1$, $L^2$, and $L^\infty$ norm errors for different FD discretizations in the case $k_1 = 0.7264$ nm$^{-1}$. The number of intervals $N$ is chosen to form a scaled sequence, starting from $N = 200$, successively multiplied by a factor of 1.5, and then rounded to the nearest integer. We indicate by $h$ the mesh size. As expected, the overall error decreases as the grid resolution is refined. Figure~\ref{loglogerroriDF} shows a log–log plot of the errors reported in Table~\ref{tollconstant}. The slopes of these curves corresponding to $s_1=1.995$, $s_2=1.994$ and $s_\infty=1.992$ for the $L_1$ ,$L_2$, $L_\infty$ norms, prove the second order accuracy of the FD-scheme. 
 
\begin{table}[h!]
\centering
\begin{tabular}{|c|c|c|c|c|}
\hline
$N$ & $h$ [nm] & $||\Psi_{FD}-\Psi_{ANA}||_{L^1}$ & $||\Psi_{FD}-\Psi_{ANA}||_{L^2}$ & $||\Psi_{FD}-\Psi_{ANA}||_{L^\infty}$ \\ \hline
$200$ & 0.6750 & 67.6794 & 6.6802 & 0.9723 \\ \hline
$300$ & 0.4500 & 29.9604 & 2.9688 & 0.4383 \\ \hline
$450$ & 0.3000 & 13.2281 & 1.3121 & 0.1948 \\ \hline
$675$ & 0.2000 & 5.8558 & 0.5810 & 0.0864 \\ \hline
$1013$ & 0.1333 & 2.5946 & 0.2575 & 0.0383 \\ \hline
$1520$ & 0.0888 & 1.1511 & 0.1143 & 0.0170 \\ \hline
$2280$ & 0.0592 & 0.5113 & 0.0508 & 0.0076\\ \hline
$3420$ & 0.0395 & 0.2272 & 0.0226 & 0.0034 \\ \hline
$5130$ & 0.0263 & 0.1010 & 0.0100 & 0.0015 \\ \hline
$7695$ & 0.0175 & 0.0449 & 0.0045 & 6.6371 $\cdot 10^{-4}$ \\ \hline
$11543$ & 0.0117 & 0.0200 & 0.0020 & 2.9521$\cdot 10^{-4}$ \\ \hline
$17315$ & 0.0078 & 0.0090 & 8.9083$\cdot 10^{-4}$ & 1.3273$\cdot 10^{-4}$ \\ \hline
$25973$ & 0.0052 & 0.0043 & 4.2351$\cdot 10^{-4}$ & 6.3120$\cdot 10^{-5}$ \\ \hline
\end{tabular}
\caption{$L^1$, $L^2$, $L^{\infty}$ norm of the errors for different grid discretizations.}
\label{tollconstant}
\end{table}

\subsection{Linear potential energy profiles} \label{SEC34}
In the previous subsection, we compared the analytical solution with the results obtained using the WKB and FD methods for a constant potential case. However, realistic physical simulations typically involve more complex potential energy profiles, for which analytical solutions are generally unavailable. Even for relatively simple configurations, such as the linear and ramp potentials \eqref{linpot}-\eqref{potentialRTD}, deriving a closed-form solution is nontrivial. Consequently, a direct comparison with an exact solution is not feasible. Instead, we focus on a numerical verification, demonstrating that both schemes (WKB and FD) achieve second-order accuracy for these benchmark potentials, and compare the obtained results with a reference solution, computed on a very fine mesh with the standard finite-difference method.\\

We consider here the linear potential energy profile \eqref{linpot} with $k_1 = 0.7264$ nm$^{-1}$. To assess the accuracy of the numerical results, we introduce, for two uniform grids of step sizes $h$ and $2h$, the quantity
\begin{equation}
E_p(h)=||\Psi_{2h}-\Psi_{h}||_{L^p}\,,
\end{equation}
where $\Psi_h$ denotes the numerical solution of equation \eqref{SCH} with the corresponding boundary conditions, obtained with the WKB or FD method using step size $h$, and $||\cdot||_p$ denotes the $L^p$ norm. The observed convergence rate is then computed as
\begin{equation}
    \alpha_p=\log_2\left(\frac{E_p(2h)}{E_p(h)}\right).
\end{equation}

Tables \ref{accuracylinearWKB} and \ref{accuracylinearFD} report the errors $E_p(h)$ measured in the $L^1$, $L^2$, and $L^{\infty}$ norms for the linear test case at different grid resolutions. Here, $N$ denotes the number of intervals in the spatial discretization. The tables also report the computational time required to obtain the numerical solution for each spatial discretization associated with the step size $h$.
\begin{table}[ht]
\centering
\small
\renewcommand{\arraystretch}{1.2}  
\begin{tabular}{|c|c|c|c|c|c|c|c|c|}
\hline
 $N$ & $h$ & $E_1(h)$ & Order & $E_2(h)$ & Order & $E_\infty(h)$ & Order & Time (s) \\
\hline
\begin{tabular}{@{}c@{}}400\\800\\1600\\3200\end{tabular} &
\begin{tabular}{@{}c@{}}0.3375\\0.1688\\0.0844\\0.0422\end{tabular} &
\begin{tabular}{@{}c@{}}0.0063\\0.0015\\3.8599e-04\\9.6435e-05\end{tabular} &
\begin{tabular}{@{}c@{}}\\2.0148\\2.0033\\2.0009\end{tabular} &
\begin{tabular}{@{}c@{}}5.9415e-04\\1.4745e-04\\3.6790e-05\\9.1930e-06\end{tabular} &
\begin{tabular}{@{}c@{}}\\2.0106\\2.0028\\2.0007\end{tabular} &
\begin{tabular}{@{}c@{}}8.8465e-05\\2.1867e-05\\5.4603e-06\\1.3699e-06\end{tabular} &
\begin{tabular}{@{}c@{}}\\2.0163\\2.0017\\1.9949\end{tabular} &
\begin{tabular}{@{}c@{}} 0.2041 \\ 0.3201\\ 0.5119 \\ 0.8878 \end{tabular}\\
\hline
\end{tabular}
\caption{Accuracy in the computation of $\Psi$, in the linear test case and for the WKB scheme.}
\label{accuracylinearWKB}
\end{table}

\begin{table}[ht]
\centering
\renewcommand{\arraystretch}{1.2}  
\begin{tabular}{|c|c|c|c|c|c|c|c|c|}
\hline
 $N$& $h$ & $E_1(h)$ & Order & $E_2(h)$ & Order & $E_\infty(h)$ & Order & Time (s)  \\
\hline
\begin{tabular}{@{}c@{}}1600\\3200\\6400\\12800\end{tabular} &
\begin{tabular}{@{}c@{}}0.0844\\0.0422\\0.0211\\0.0105\end{tabular} &
\begin{tabular}{@{}c@{}}2.6915\\0.6713\\0.1677\\0.0419\end{tabular} &
\begin{tabular}{@{}c@{}}\\2.0033\\2.0011\\2.0002\end{tabular} &
\begin{tabular}{@{}c@{}}0.2623\\0.0654\\0.0163\\0.0041\end{tabular} &
\begin{tabular}{@{}c@{}}\\2.0031\\2.0010\\2.0001\end{tabular} &
\begin{tabular}{@{}c@{}}0.0369\\0.0093\\0.0023\\5.7804e-04\end{tabular} &
\begin{tabular}{@{}c@{}}\\1.9961\\2.0007\\2.0001\end{tabular} &
\begin{tabular}{@{}c@{}}0.2843\\1.1121\\7.0024\\50.8148\end{tabular}\\
\hline
\end{tabular}
\caption{Accuracy in the computation of $\Psi$, in the linear test case and  for the FD scheme.} 
\label{accuracylinearFD}
\end{table}

\begin{figure}[ht]
\center
    \includegraphics[width=0.65\textwidth]{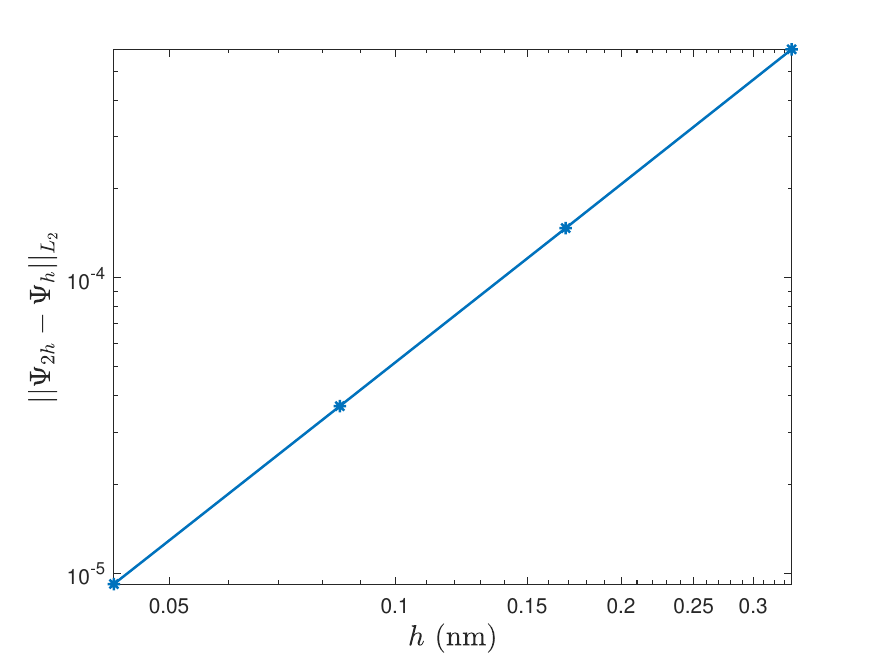} 
\caption{Log-Log plot of the error $\|\Psi_{2h}-\Psi_h\|_{L^2}$ versus the mesh size $h$ for the WKB scheme with a linear energy profile. The slope of the fitted line is $s=2.0045$, indicating second-order convergence}
\label{loglogWKB}
\end{figure}

For both the WKB (see Tab. \ref{accuracylinearWKB}) and FD (see Tab. \ref{accuracylinearFD}) schemes, the observed convergence rates for the wave function $\Psi$ are consistently close to 2 under grid refinement and for all considered norms, thereby confirming the expected second-order accuracy of the methods. This behavior, in the case of the WKB scheme, is illustrated in Fig. \ref{loglogWKB}, which provides a graphical representation of the data reported in Table \ref{accuracylinearWKB}, showing the Log-Log plot of the $L^2$-norm errors for the wave function $\Psi$ as a function of the mesh size $h$. The slope of the fitted error curve is $2.0045$, further confirming the second-order convergence of the method. 

Now let us compare both (FD- and WKB-) numerical results with those of a reference solution, obtained via the standard FD-method on a very fine mesh, employing 16000 intervals, for the linear energy profile.
Table~\ref{ConfrontoWKBDFLinear} reports the errors between the wave function $\Psi$ computed with the WKB and FD schemes using different numbers of intervals $N$ and the reference solution. The table also includes the corresponding computational times for both methods.

A comparison of the errors (Tab.~\ref{ConfrontoWKBDFLinear}) shows that the WKB scheme has an \(L^2\) difference of order \(10^{-3}\) from the reference solution already on relatively coarse grids (e.g. $N = 400$), whereas the FD method requires significantly finer discretizations to reach a comparable error level. This indicates that the WKB approach can achieve a given accuracy with fewer grid points, resulting in lower computational costs and thus smaller computational times.

\begin{figure}
    \centering
    \includegraphics[width=0.8\linewidth]{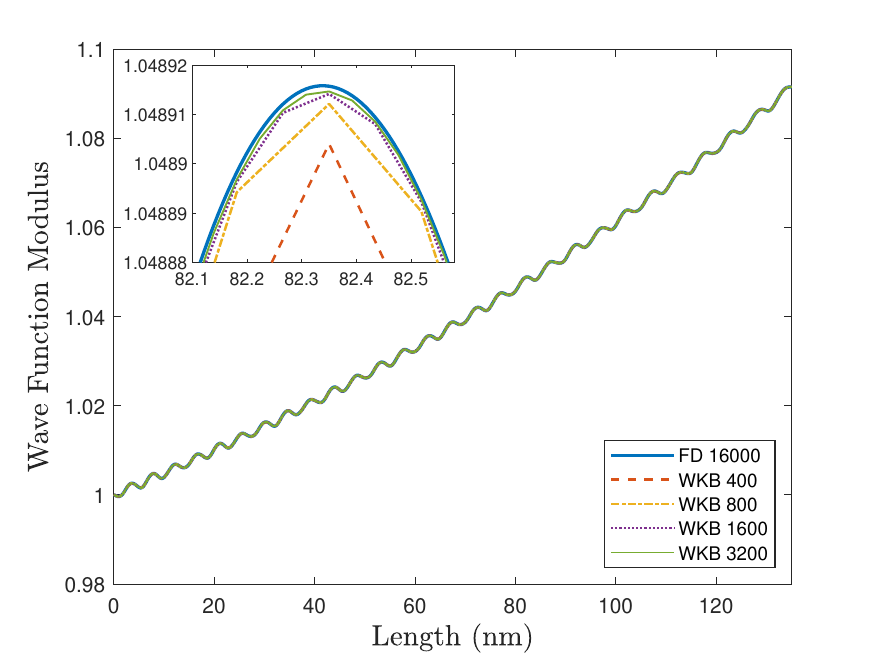}
    \caption{Comparison of the wave function modulus $|\Psi(x)|$ for the linear potential energy profile, computed with the WKB scheme on different grids and with the FD scheme on a refined reference grid.}
    \label{GraficiWKBDFLinear}
\end{figure}

Let us also remark a sort of saturation in the error of the WKB-scheme with respect to the reference solution. This comes from the fact that the reference solution is obtained using a highly refined, second-order FD discretization and therefore does not represent an exact solution.  The observed plateau may therefore reflect the finite accuracy of the reference solution.
This trend is further confirmed by Fig.~\ref{GraficiWKBDFLinear}, which compares the modulus of $\Psi$ for a linear energy potential profile, computed first with the FD scheme on a very fine mesh of 16000 intervals and then with the WKB method using different step sizes $h$.
\begin{table}[ht]
\centering
\begin{tabular}{|c|c|c|c|c|c|}
\hline
 $N$ & $h$ & $||\Psi_{ref}-\Psi_{WKB}||_{L_2}$ & Time (s) & $||\Psi_{ref}-\Psi_{FD}||_{L_2}$ & Time (s) \\ \hline
$400$ & 0.3375 &  0.0010 & 0.2041 & 1.4050 & 0.0663 \\ \hline
$800$ & 0.1688 &  9.1706e-04 & 0.3201 & 0.3487 & 0.1091\\ \hline
$1600$ & 0.0844 & 8.9462e-04 & 0.5119 & 0.0864 & 0.2843\\ \hline
$3200$ & 0.0422 &  8.8906e-04 & 0.8878 & 0.0209 & 1.1121\\ \hline
\end{tabular}
\caption{$L_2$ norm errors between a FD-reference solution and the WKB-solution on several grids.}
\label{ConfrontoWKBDFLinear}
\end{table}

\begin{figure}
    \centering
    \includegraphics[width=0.8\linewidth]{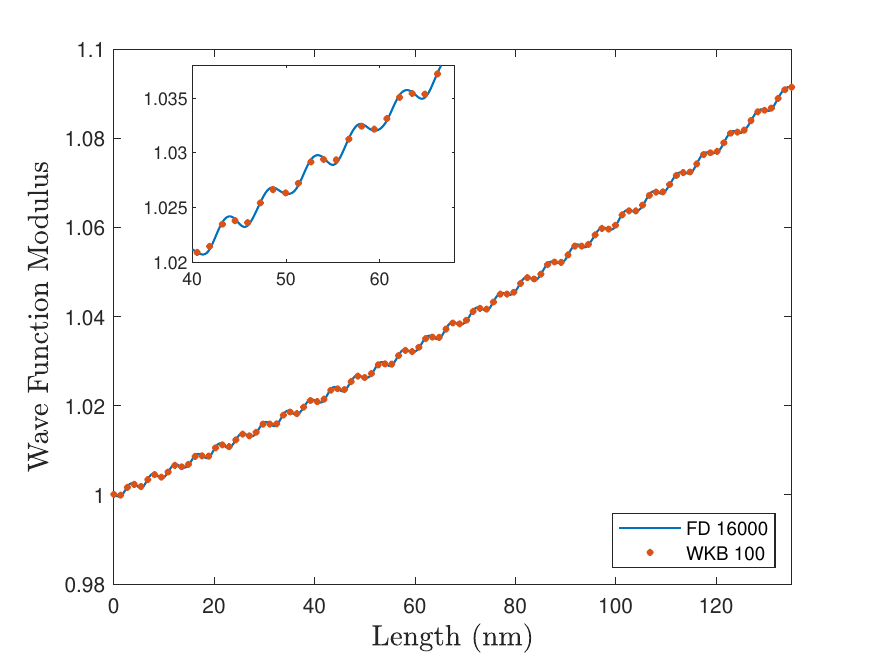}
    \caption{Comparison between the wave function modulus $|\Psi(x)|$, computed via the FD and WKB schemes.}
    \label{WKB100}
\end{figure}

According to Tab.\ref{accuracylinearWKB}, Tab.\ref{accuracylinearFD} and \ref{ConfrontoWKBDFLinear}, the finite-difference scheme requires a substantially larger number of grid points, and hence longer simulation times, to achieve an accuracy level comparable to that of the WKB method. This behavior can be attributed to the fact that the WKB approach inherently captures the oscillatory structure of the wave function more efficiently, yielding accurate results even on coarser grids. Figure \ref{WKB100} provides a visual confirmation of these results by showing the modulus of the wave function computed with the finite-difference scheme using 16000 intervals and with the WKB scheme using only 100 intervals. Despite the much coarser discretization, the WKB solution successfully reproduces the oscillatory structure of the finite-difference result. All this highlights a significant computational advantage of the WKB method over the finite-difference scheme, as fewer grid points are needed to reach the same accuracy, thereby reducing both memory usage and computational time.

According to formula \eqref{trans_curr}, the value of the probability current density $J(x)$, corresponding to $k_1=0.7264$ nm$^{-1}$, is 1.0728 fs$^{-1}$nm and is the same whether the WKB or the FD method is used.

\subsection{RTD potential energy profile}\label{SEC33}

We now turn to the most physically relevant test case, namely the resonant tunneling diode (RTD) potential energy profile introduced in \eqref{potentialRTD}. In contrast to the previous benchmark configurations, this profile combines piecewise linear regions with sharp transitions, mimicking the presence of heterostructure barriers and quantum wells. As such, it represents a significantly more challenging scenario for numerical schemes, due to both the high oscillatory behavior of the solution and the loss of regularity of the potential at the transition points $a_i$, $i=1,2,\ldots,6$. In all simulations presented in this subsection, we set $k_1=0.79$ nm$^{-1}$. In particular, the jump discontinuities of $V(x)$ at $a_2,a_3,a_4,a_5$ and the changes of slope at $a_1,a_6$ induce complex interference patterns and localized oscillations in the wave function.

Table \ref{accuracyrampWKB} reports the discretization errors $E_p(h),\ p=1,2,\infty$, together with the corresponding convergence orders and computational times. As in the linear case, the WKB method exhibits a clear second-order convergence rate, as confirmed by the systematic reduction of the error by a factor of approximately four when the mesh size is halved. This result is particularly noteworthy given the non-smooth nature of the RTD potential, which includes both jump discontinuities and changes of slope. Despite these irregularities, the WKB scheme maintains its expected convergence behavior, demonstrating its robustness in realistic device configurations.

\begin{table}[ht]
\centering
\small
\renewcommand{\arraystretch}{1.2}  
\begin{tabular}{|c|c|c|c|c|c|c|c|c|}
\hline
 $N$ & $h$ & $E_1(h)$ & Order & $E_2(h)$ & Order & $E_\infty(h)$ & Order & Time (s) \\
\hline
\begin{tabular}{@{}c@{}}864\\1728\\3456\\6912\end{tabular} &
\begin{tabular}{@{}c@{}}0.1563\\0.0781\\0.0391\\0.0195\end{tabular} &
\begin{tabular}{@{}c@{}}0.0015\\3.6425e-04\\9.0943e-05\\2.2725e-05\end{tabular}&
\begin{tabular}{@{}c@{}}\\2.0058\\2.0019\\2.0007\end{tabular} &
\begin{tabular}{@{}c@{}}1.3815e-04\\3.4415e-05\\8.5951e-06\\2.1481e-06\end{tabular}  &
\begin{tabular}{@{}c@{}}\\2.0051\\2.0014\\2.0005\end{tabular}&
\begin{tabular}{@{}c@{}}2.0793e-05\\5.1846e-06\\1.2974e-06\\3.2431e-07\end{tabular} &
\begin{tabular}{@{}c@{}}\\2.0038\\1.9986\\2.0002\end{tabular} &
\begin{tabular}{@{}c@{}} 0.0958\\0.1395\\0.1971\\ 0.3003 \end{tabular}\\
\hline
\end{tabular}
\caption{Accuracy of the ramp test case for the WKB scheme.}
\label{accuracyrampWKB}
\end{table}

A crucial numerical aspect in this test case concerns the alignment of the computational grid with the discontinuity points of the potential. We require that all transition points $a_i$, $i=1,2,\ldots,6$ must coincide with grid nodes to avoid spurious numerical artifacts. This requirement imposes a structural constraint on the mesh: the number of intervals must satisfy
$$
N = 27\beta, \qquad \beta \in \mathbb{N},
$$
where $\beta$ represents the refinement factor. Given the chosen parameter set, this condition stems from the fact that the greatest common divisor of the transition points is 5 nm, which defines the coarsest admissible discretization.

\begin{figure}[ht]
    \centering
    \includegraphics[width=0.8\linewidth]{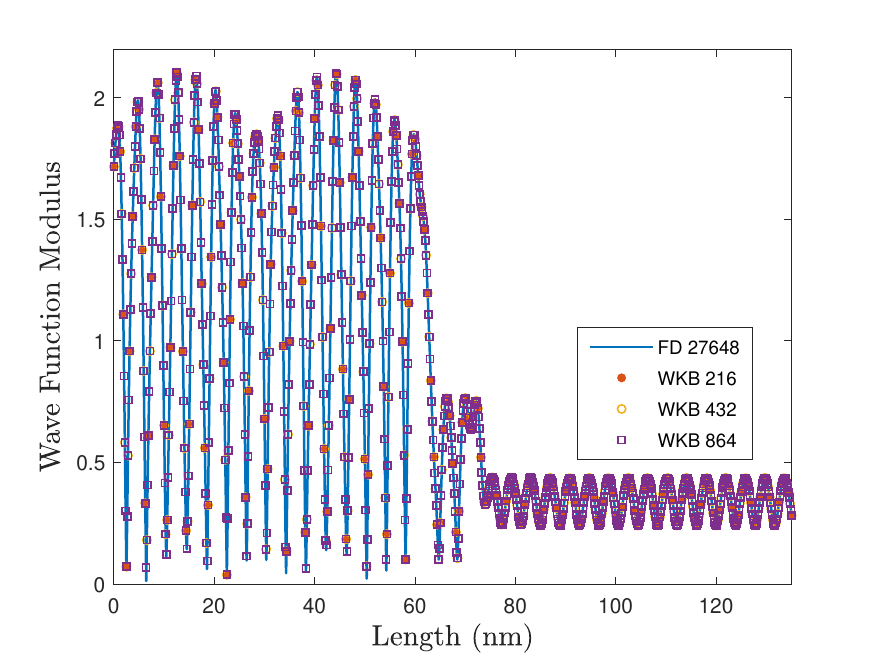}
    \caption{Comparison of the wave function modulus $|\Psi(x)|$ computed with the FD and WKB schemes.}
    \label{GraficiWKBDFRamp}
\end{figure}

Figure \ref{GraficiWKBDFRamp} shows the modulus of the wave function $\vert\Psi(x)\vert$ computed with the WKB method for several mesh sizes, compared to a (refined) reference FD solution $\Psi_{ref}$. It has been obtained by discretizing the domain in 27648 intervals. Even on relatively coarse grids, the WKB solutions are almost indistinguishable from the reference, capturing both the high-frequency oscillations in the quantum well region and the attenuated oscillations beyond the barriers.

\begin{figure}[ht]
    \centering
    \includegraphics[width=0.8\linewidth]{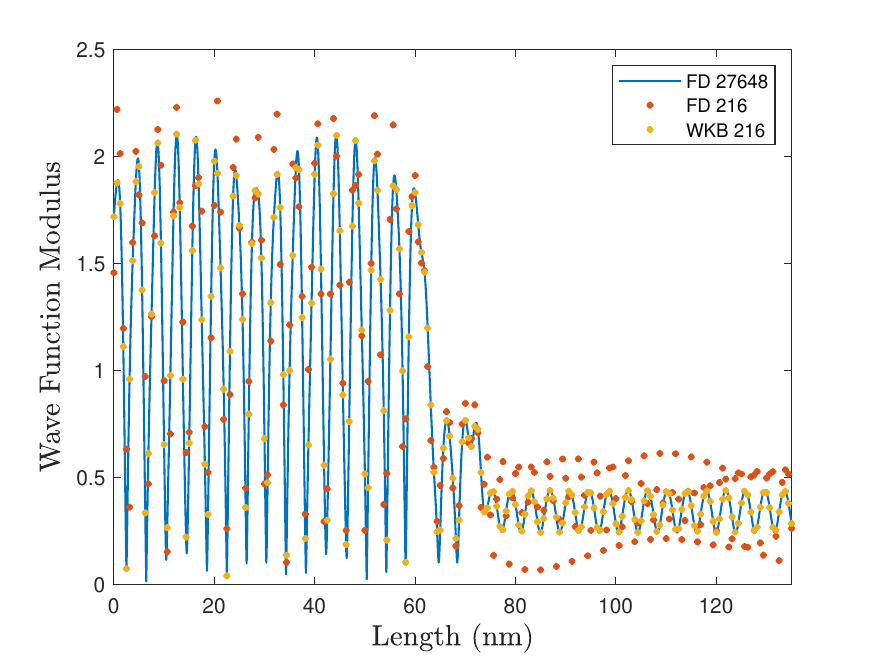}
    \caption{Comparison of the wave function modulus $|\Psi(x)|$ computed using the WKB and finite-difference schemes on a 216 interval grid, and the FD reference solution on a 27648 interval grid.}
    \label{WKB217}
\end{figure}

A more stringent comparison is provided in Figure \ref{WKB217}, where both WKB and FD solutions are computed on a very coarse grid (216 intervals). The contrast is evident: the WKB solution remains in excellent agreement with the reference solution, whereas the FD solution fails to resolve the oscillations, leading to large qualitative and quantitative errors.

This observation is quantitatively confirmed computing the $L^2$ error of both the WKB and the FD method, 
$$
||\Psi_{ref}-\Psi_{WKB}||_{L_2} = 0.0329, \qquad ||\Psi_{ref}-\Psi_{FD}||_{L_2} = 4.4935,
$$
i.e. more than two orders of magnitude larger.

The superior performance of the WKB scheme can be explained by its intrinsic ability to incorporate the oscillatory structure of the solution into the numerical formulation. In the RTD configuration, the wave function exhibits rapid oscillations inside the quantum well, due to resonant states, phase shifts across barriers, associated with tunneling phenomena, and modulated amplitudes driven by the varying potential. Standard FD schemes must explicitly resolve all these oscillations, requiring extremely fine meshes. In contrast, the WKB approach effectively filters out the dominant oscillatory phase, allowing the remaining problem to be solved on much coarser grids without loss of accuracy.

Finally, we verify that both numerical approaches yield consistent physical observables. Using formula \eqref{trans_curr}, the computed probability current density for this configuration is $J\approx 0.1077$ fs$^{-1}$nm,
and is identical for both WKB and FD solutions, confirming that the WKB method preserves the correct transport properties of the system.

These results clearly demonstrate that the WKB method significantly outperforms the finite-difference scheme in realistic device configurations, achieving high accuracy on coarse grids while drastically reducing computational cost.




 \section{Conclusions and perspectives}\label{SECC}
In this work, we developed a WKB-based numerical method for the efficient solution of the fourth-order Schr\"{o}dinger equation arising in semiconductor modeling beyond the parabolic band approximation.

Under the assumptions of Section~\ref{SEC:analysis}, the initial-value formulation is well-posed and $\epsilon$-uniformly stable, with second-order nodal convergence for fixed $\epsilon$.

The proposed approach successfully captures the highly oscillatory nature of the solution while allowing for coarse spatial discretizations. Numerical experiments demonstrate that the WKB scheme achieves comparable or superior accuracy to standard finite-difference methods at a significantly reduced computational cost.

Future work will focus on the extension of this framework to evanescent regimes and on its integration into self-consistent quantum transport models.

\bigskip 
\bigskip

{\bf Declaration of competing interests.} Authors have nothing to declare.

{\bf Acknowledgments.}
The authors would like to express their gratitude to Prof. C. Negulescu for insightful and stimulating discussions. The authors acknowledge the support from INdAM (GNFM) and from MUR project PRIN {\it Transport phonema in low dimensional structures: models, simulations and theoretical aspects} CUP E53D23005900006. \\

{\bf Declaration of generative AI and AI-assisted technologies in the manuscript preparation process.}
During the preparation of this work, the authors used ChatGPT (OpenAI) to assist with improving the language, clarity, and organization of the manuscript. The authors reviewed and edited the resulting content and take full responsibility for the content of the publication.

\end{document}